\documentclass[aps,prb,reprint,superscriptaddress,amsmath,amssymb]{revtex4-2}

\usepackage{graphicx}
\usepackage{bm}
\usepackage{url}
\usepackage[colorlinks=true,linkcolor=blue,citecolor=blue,urlcolor=blue]{hyperref}
\usepackage{orcidlink}
\graphicspath{{figures/}}

\newcommand{\PaperADOI}{10.5281/zenodo.24839075}
\newcommand{\PaperAAuthorsBib}{Raeisdanaei, Zahra and Amirkhani, Mohammad Hossein and Ahmadkhan Kordbacheh, Amirhossein}
\newcommand{\orcid}[1]{\,\orcidlink{#1}}
\newcommand{\alloy}{\mathrm{TlBi}(\mathrm{S}_{1-x}\mathrm{Se}_x)_2}
\newcommand{\tls}{TlBiS$_2$}
\newcommand{\tlse}{TlBiSe$_2$}
\newcommand{\GF}{\Gamma{+}3F}

\begin{document}
\raggedbottom

\title{Composition--pressure topological phase diagram of \texorpdfstring{$\alloy$}{TlBi(S1-xSex)2} calibrated against photoemission:
Band inversions at \texorpdfstring{$\Gamma$}{Gamma} and \texorpdfstring{$F$}{F} and the origin of the Raman anomalies}

\author{Zahra Raeisdanaei\orcid{0009-0002-2655-3941}}
\email{Raeisdanaei.Z@gmail.com}
\affiliation{Department of Physics, University of Tehran, Tehran, Iran}
\author{Mohammad Hossein Amirkhani\orcid{0009-0008-0459-6813}}
\email{Mohammad.H.Amirkhani@gmail.com}
\affiliation{Department of Physics, Iran University of Science and Technology, Tehran, Iran}
\author{Amirhossein Ahmadkhan Kordbacheh\orcid{0000-0002-3888-0731}}
\email[Contact author: ]{AKordbacheh@iust.ac.ir}
\affiliation{Department of Physics, Iran University of Science and Technology, Tehran, Iran}

\date{\today}

\begin{abstract}
We determine the bulk topological phase diagram of rhombohedral $\alloy$ as a function of Se content $x$ and hydrostatic pressure from relativistic density-functional theory with all lattice degrees of freedom relaxed, and we place it on the experimental pressure axis. In PBE the strong-topological-insulator (STI) phase occupies a window of about 4~GPa bounded by the loss of the $\Gamma$ inversion and by the simultaneous inversion of the three $F$ points; leave-one-out tests fix both boundaries to within 0.04--0.7~GPa. PBE nevertheless classifies every composition as an STI at its equilibrium and at its measured lattice, in conflict with photoemission (ARPES), which finds a transition near $x=0.5$. We resolve this conflict with a single gap correction $\Delta$ that opens the inverted gap at $\Gamma$ and the normal gap at $F$ by the same amount and that is evaluated at the measured lattices. Anchoring $\Delta$ to the ARPES critical composition alone gives $\Delta=0.38\pm0.02$~eV. Without further adjustment, the calibrated phase diagram reproduces the bulk gaps of \tls{} (0.19~eV) and \tlse{} (0.19~eV at $\Gamma$, with the band edges at $\Gamma$), and it predicts the $\Gamma$ inversion of \tls{} at $1.8_{-0.2}^{+0.3}$~GPa and the $F$ inversion of \tlse{} at $2.5_{-0.3}^{+0.3}$~GPa, coinciding with the two Raman anomalies at 1.8 and 2.5~GPa. \tls{} therefore turns from trivial into an STI under pressure and reaches the $\GF$ phase only above its structural transition, whereas the 0.5~GPa Raman feature lies below every band inversion. The $\GF$ phase has $Z_4=0$ and an even mirror Chern number, and it is the cation-ordered descendant of the SnTe-class topological crystalline insulator, with in-gap surface states on the mirror line.
\end{abstract}

\maketitle

\section{Introduction}
\label{sec:intro}

A three-dimensional strong topological insulator (STI) is defined by a $\mathbb{Z}_2$ index that can change only when the bulk gap closes~\cite{Fu2007a,Hasan2010,Qi2011}. In centrosymmetric crystals that index follows from the inversion eigenvalues of the occupied states at the eight time-reversal-invariant momenta (TRIMs)~\cite{Fu2007}, so a topological transition can be traced one band inversion at a time. The rhombohedral thallium chalcogenides are a natural place to do so. \tlse{} hosts a single surface Dirac cone~\cite{Lin2010,Yan2010,Sato2010,Kuroda2010,Chen2010}, and photoemission (ARPES) on the solid solution $\alloy$ shows a composition-driven transition from a trivial insulator to an STI near $x\approx0.5$~\cite{Xu2011,Sato2011,Souma2012}, accompanied by an unusual gapped Dirac state near the transition~\cite{Sato2011,Souma2012}. Pressure provides a second, continuous handle: Raman anomalies in \tls{} near 0.5 and 1.8~GPa~\cite{Rajaji2019} and in \tlse{} near 2.5~GPa~\cite{Rajaji2023} have been attributed to band inversions at $\Gamma$ and at the three $F$ points, the latter producing a topological crystalline insulator (TCI)~\cite{Fu2011,Hsieh2012}, and all three compounds become superconducting at still higher pressure~\cite{Pei2022}.

Calculations reproduce these trends only qualitatively. Semilocal density-functional theory disagrees with experiment on the ground state of \tls{}, which ARPES finds trivial~\cite{Xu2011,Sato2011} while several calculations find it topological~\cite{Yan2010,Zhang2015}, and calculated transition pressures are routinely compared with measured ones without a common pressure scale. Two ingredients are missing: a phase diagram over the whole alloy series with every structural degree of freedom relaxed, and a quantitative account of the semilocal error in the band ordering, which in the band-inversion regime is known to have the opposite sign from the usual gap underestimate~\cite{Yazyev2012}.

Here we supply both. We map the topological phases of $\alloy$ under hydrostatic pressure with PBE and spin--orbit coupling, compute the $\mathbb{Z}_2$ and $Z_4$ invariants of 68 structures~\cite{Po2017,Khalaf2018}, and quantify the numerical uncertainty of the phase boundaries. We then show that a single, physically motivated gap correction, anchored only to the ARPES critical composition and evaluated at the measured lattices, turns the PBE diagram into an experimentally calibrated one. The calibrated diagram reproduces the measured gaps of both end members and predicts the pressures of the \tls{} and \tlse{} Raman anomalies quantitatively; it reassigns the 1.8~GPa anomaly of \tls{} to the trivial-to-STI transition and shows that the 0.5~GPa feature is not a band inversion. Finally, we establish the crystalline topology of the compressed phase from parity counting and from its structural relation to SnTe, and we compute its surface states.

\section{Computational methods}
\label{sec:methods}

\subsection{Electronic structure and alloy model}

We used \textsc{Quantum ESPRESSO} 7.4.1~\cite{Giannozzi2009,Giannozzi2017} with the PBE functional~\cite{Perdew1996} and fully relativistic optimized norm-conserving Vanderbilt pseudopotentials of the SG15 type~\cite{Hamann2013,Schlipf2015,Scherpelz2016}, with 13 (Tl), 15 (Bi), and 6 (S, Se) valence electrons. Spin--orbit coupling (SOC) was included self-consistently in all electronic-structure calculations. Plane-wave and charge-density cutoffs were 70 and 280~Ry, and self-consistent calculations used an unshifted $12\times12\times12$ Monkhorst--Pack mesh~\cite{Monkhorst1976} with Marzari--Vanderbilt smearing of 0.005~Ry~\cite{Marzari1999}. The total energy is converged to 0.5~meV/atom and the direct gap at $\Gamma$ to 0.2~meV~\cite{SM}.

\begin{figure}[!tbp]
\includegraphics[width=\columnwidth]{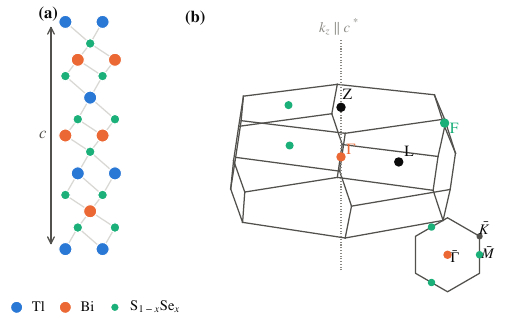}
\caption{(a) Layer sequence of rhombohedral $\alloy$ in the hexagonal setting. Tl and Bi occupy inversion centers; the chalcogen sites at $\pm(u,u,u)$ carry the virtual S$_{1-x}$Se$_x$ atom. (b) Bulk Brillouin zone with the TRIMs $\Gamma$, $Z$, $F$, and $L$ (smaller symbols mark the two further $F$ points) and the (0001) surface Brillouin zone. $\Gamma$ and $Z$ project onto $\bar\Gamma$; the three $F$ points, like the three $L$ points, project onto the three $\bar M$ points.}
\label{fig:structure}
\end{figure}

The four-atom primitive cell of $R\bar{3}m$ has Tl at the origin, Bi at $(\frac12,\frac12,\frac12)$, and two chalcogens at $\pm(u,u,u)$ [Fig.~\ref{fig:structure}(a)]; both cations are inversion centers. Intermediate compositions were treated in the virtual-crystal approximation (VCA)~\cite{Bellaiche2000} with a mixed chalcogen pseudopotential $V_X=xV_{\mathrm{Se}}+(1-x)V_{\mathrm{S}}$ for $x=0$, 0.20, 0.35, 0.40, 0.45, 0.50, 0.55, 0.60, 0.65, 0.80, and 1. Structures at $x=0$ and 0.20 come from variable-cell relaxation; for the other compositions $c/a$ and $u$ were optimized at fixed volume (residual pressures $-0.02$ to $-0.11$~GPa). Three 16-atom cells with layered, mixed, and clustered S/Se order at $x=0.50$ test the VCA.

\subsection{Topological invariants and symmetry indicators}

For the equilibrium series we built 32 spinor Wannier functions from $s$ and $p$ projections on all sites with Wannier90 3.1.0~\cite{Marzari1997,Souza2001,Pizzi2020}; the interpolated bands follow DFT within 9~meV in a $\pm1.5$~eV window. Wilson loops on the six time-reversal-invariant planes were computed with WannierTools 2.7.1~\cite{Wu2018,Soluyanov2011,Yu2011}. Inversion eigenvalues were obtained from the irreducible representations of the SOC eigenstates at the TRIMs. With $n_K^{\pm}$ the number of occupied bands of even or odd parity at TRIM $K$ (20 occupied Kramers pairs), the strong index and the $Z_4$ indicator are~\cite{Fu2007,Po2017,Khalaf2018}
\begin{equation}
\begin{gathered}
(-1)^{\nu_0}=\prod_{K}(-1)^{n_K^-/2},\\
z_4=\frac{1}{4}\sum_{K}\left(n_K^{+}-n_K^{-}\right)\bmod 4 ,
\end{gathered}
\label{eq:invariants}
\end{equation}
where $K$ runs over all eight TRIMs. We follow the two relevant band orderings through the signed direct gaps
\begin{equation}
s_\Gamma=-\xi_v(\Gamma)\,\Delta_\Gamma,\qquad s_F=+\xi_v(F)\,\Delta_F ,
\label{eq:signedgaps}
\end{equation}
where $\Delta_K$ is the direct gap and $\xi_v(K)=\pm1$ the parity of the highest occupied Kramers pair. Thus $s_\Gamma>0$ means that $\Gamma$ is inverted and $s_F>0$ that the $F$ points have normal ordering; the STI phase is the region $s_\Gamma>0$, $s_F>0$. In this convention a correction that opens both gaps lowers $s_\Gamma$ and raises $s_F$.

\subsection{Hydrostatic pressure and fixed-cell calculations}

Hydrostatic pressure was applied at $x=0$, 0.20, 0.50, 0.80, and 1 by variable-cell optimization within $R\bar{3}m$, relaxing $a$, $c$, and $u$. Each structure was followed by a self-consistent calculation on the $12\times12\times12$ mesh and a parity analysis, and is reported at its final pressure. Including the equilibrium structure, each composition has four (seven for $x=0$) points; volumes were fitted to the third-order Birch--Murnaghan equation of state~\cite{Birch1947}. The transition pressures $P_c$ (zero of $s_\Gamma$) and $P_F$ (zero of $s_F$) are given by linear interpolation between the bracketing points; quadratic and global fits~\cite{SM} and a leave-one-out test, in which each calculated point is removed in turn and both interpolations are repeated, define their uncertainty.

To separate cell shape from volume we computed fixed-cell structures at the measured volumes over a range of $c/a$ and at the lattice parameters of earlier experiments and calculations~\cite{Ozer1996,Rajaji2019,Toubektsis1987,Hoang2008,Singh2012,Eremeev2011}, always relaxing $u$. Residual forces of the relaxations were translated into gap uncertainties through the stiffness of the $A_{1g}$ mode, which is the $u$ coordinate at fixed cell, obtained from the phonon force constants: $\delta u=F_z/(k_{A_{1g}}c)$ and $\delta s_K=(\partial s_K/\partial u)\,\delta u$.

\subsection{Phonons and surface spectra}

Harmonic phonons were computed with \textsc{Phonopy}~\cite{Togo2015,Togo2023} in $2\times2\times2$ supercells with PBE forces without SOC. Spectra of the (0001) surface were obtained from 60-layer slabs built directly from the Wannier Hamiltonians, along the mirror-invariant line $-\bar M$--$\bar\Gamma$--$\bar M$. Every derived quantity, table, and figure is regenerated from the archived outputs by the scripts in the data deposit~\cite{ZenodoPaperA}.

\section{Results}
\label{sec:results}

\subsection{Equilibrium electronic structure and topology}
\label{sec:ambient}

\begin{figure*}[!tbp]
\includegraphics[width=\textwidth]{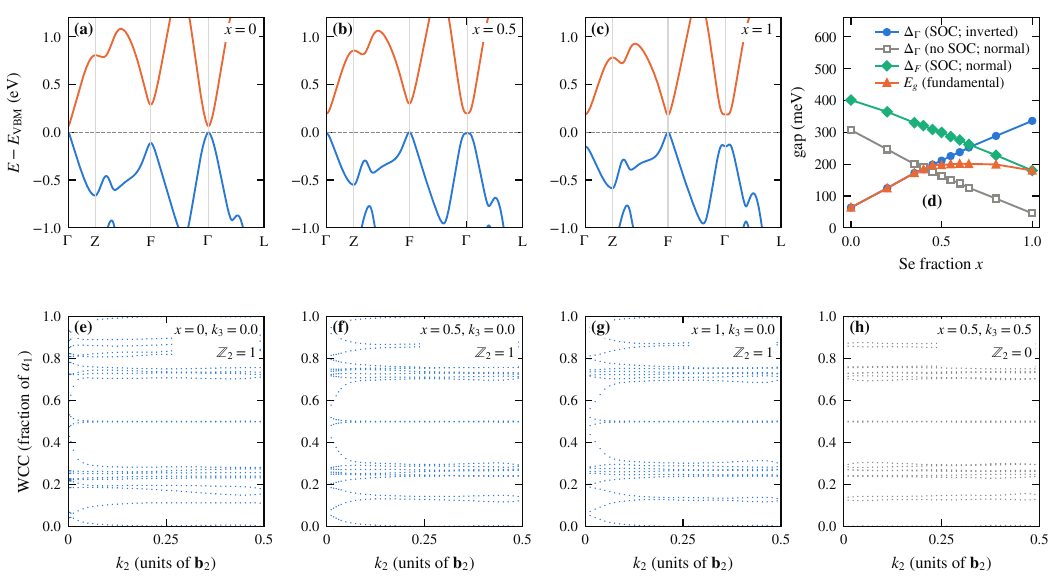}
\caption{Equilibrium electronic structure and topology. (a)--(c) PBE+SOC bands of $x=0$, 0.5, and 1 (valence bands blue, conduction bands orange). (d) Composition dependence of the direct gaps at $\Gamma$ with and without SOC, the direct gap at $F$, and the fundamental gap. (e)--(g) Wannier-charge-center (WCC) flows on the $k_3=0$ plane, which wind with $\mathbb{Z}_2=1$; (h) the $k_3=\frac12$ plane of $x=0.5$, with $\mathbb{Z}_2=0$.}
\label{fig:ambient}
\end{figure*}

\begin{table*}[!tbp]
\caption{Equilibrium PBE+SOC structures and gaps of $\alloy$. Lattice constants refer to the hexagonal setting; $V$ is the volume per formula unit. $E_g$ is the fundamental gap; $\Delta_\Gamma$ and $\Delta_F$ are the direct gaps at $\Gamma$ and $F$ with SOC; $\Delta_\Gamma^{\mathrm{noSOC}}$ is the gap at $\Gamma$ without SOC. Gaps in meV. The last column gives the Wilson-loop indices.}
\label{tab:equilibrium}
\begin{ruledtabular}
\begin{tabular}{cccccccccc}
$x$ & $a$ (\AA) & $c$ (\AA) & $u$ & $V$ (\AA$^3$) & $E_g$ & $\Delta_\Gamma$ & $\Delta_\Gamma^{\mathrm{noSOC}}$ & $\Delta_F$ & $(\nu_0;\nu_1\nu_2\nu_3)$ \\
\hline
0.00 & 4.170 & 22.07 & 0.2383 & 110.8 & 64 & 64 & 307 & 401 & $(1;000)$ \\
0.20 & 4.209 & 22.20 & 0.2388 & 113.5 & 125 & 125 & 246 & 364 & $(1;000)$ \\
0.35 & 4.236 & 22.28 & 0.2393 & 115.4 & 172 & 172 & 200 & 330 & $(1;000)$ \\
0.40 & 4.244 & 22.31 & 0.2394 & 116.0 & 184 & 184 & 189 & 321 & $(1;000)$ \\
0.45 & 4.252 & 22.33 & 0.2395 & 116.6 & 197 & 199 & 175 & 309 & $(1;000)$ \\
0.50 & 4.261 & 22.36 & 0.2396 & 117.2 & 197 & 211 & 163 & 299 & $(1;000)$ \\
0.55 & 4.269 & 22.38 & 0.2398 & 117.7 & 200 & 225 & 151 & 287 & $(1;000)$ \\
0.60 & 4.276 & 22.41 & 0.2399 & 118.3 & 201 & 238 & 139 & 276 & $(1;000)$ \\
0.65 & 4.285 & 22.42 & 0.2401 & 118.8 & 201 & 252 & 126 & 262 & $(1;000)$ \\
0.80 & 4.308 & 22.47 & 0.2404 & 120.4 & 199 & 288 & 92 & 228 & $(1;000)$ \\
1.00 & 4.339 & 22.49 & 0.2409 & 122.2 & 180 & 336 & 46 & 180 & $(1;000)$ \\
\end{tabular}
\end{ruledtabular}

\end{table*}

Table~\ref{tab:equilibrium} summarizes the equilibrium structures. PBE exceeds the measured lattice constant $a$ by 1.6\% for \tls{}~\cite{Ozer1996} and 2.1\% for \tlse{}~\cite{Toubektsis1987}, corresponding to volume excesses of 3.9\% and 6.3\%. Every composition is an STI with indices $(1;000)$ [Figs.~\ref{fig:ambient}(e)--\ref{fig:ambient}(h)], confirmed by parity analysis of the end members and by a single Dirac cone on the (0001) surface~\cite{SM}. Spin--orbit coupling drives the inversion at $\Gamma$ [Fig.~\ref{fig:ambient}(d)]: without SOC the ordering at $\Gamma$ is normal throughout, its gap closing from 307 to 46~meV across the series, while with SOC the inverted gap grows from 64 to 336~meV and the normal gap at $F$ shrinks from 401 to 180~meV. For $x\geq0.8$ the smallest direct gap lies at $F$. The explicit 16-atom configurations at $x=0.50$ give indirect gaps of 147--216~meV around the VCA value of 197~meV, a spread small compared with $\Delta_\Gamma$ and $\Delta_F$ at this composition (211 and 299~meV).

PBE thus places the whole series, including \tls{}, in the STI phase, and it places the band edges of \tlse{} at $F$, whereas ARPES finds \tls{} trivial~\cite{Xu2011,Sato2011} and the band edges of \tlse{} near $\Gamma$~\cite{Sato2010}. Both discrepancies are resolved in Sec.~\ref{sec:calib}.

\subsection{Band ordering under hydrostatic pressure}
\label{sec:pressure}

\begin{figure}[!tbp]
\includegraphics[width=\columnwidth]{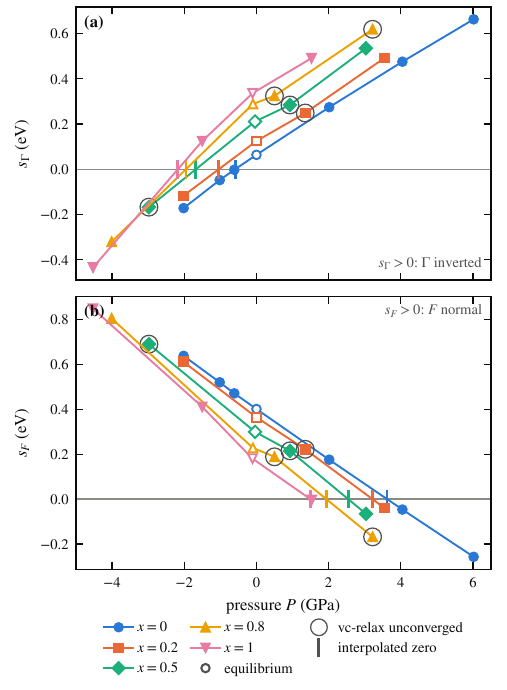}
\caption{Signed direct gaps [Eq.~\eqref{eq:signedgaps}] versus hydrostatic pressure on the PBE scale. (a) $s_\Gamma>0$ indicates inversion at $\Gamma$; (b) $s_F>0$ indicates normal ordering at $F$. Open symbols are the equilibrium structures; circles mark relaxations that stopped before formal convergence; short bars mark $P_c$ and $P_F$.}
\label{fig:gaps}
\end{figure}

Both signed gaps vary smoothly and almost linearly along the hydrostatic paths (Fig.~\ref{fig:gaps}). The $\Gamma$ gap opens under compression at $\partial s_\Gamma/\partial P=0.11$--$0.18$~eV/GPa and the $F$ gap closes at $\partial s_F/\partial P=-(0.11$--$0.13)$~eV/GPa. Tension removes the inversion at $\Gamma$, and compression inverts the three $F$ points together. Under compression $c/a$ decreases by 0.024--0.057~GPa$^{-1}$ and $u$ increases by $(0.8$--$1.9)\times10^{-3}$~GPa$^{-1}$~\cite{SM}. The residual forces of the relaxations, at most 0.033~eV/\AA, correspond to $|\delta u|\le3\times10^{-4}$ and $|\delta s_K|\le15$~meV, or at most 0.14~GPa on the boundaries.

\subsection{Equation of state and the PBE pressure scale}
\label{sec:scale}

\begin{figure}[!tbp]
\includegraphics[width=\columnwidth]{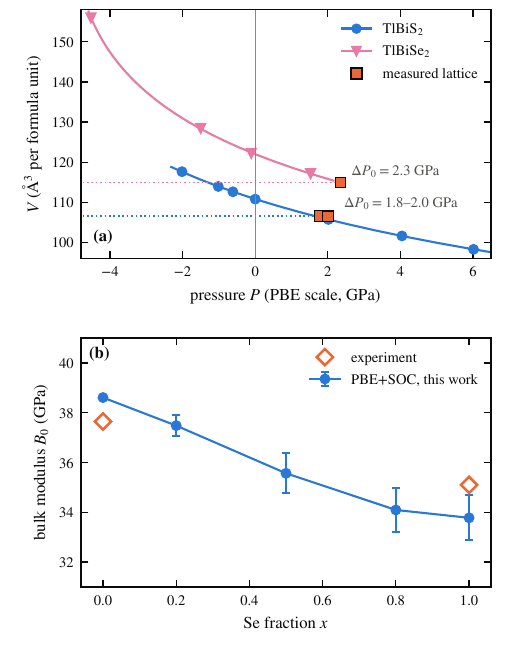}
\caption{(a) Volume versus pressure along the hydrostatic paths of \tls{} and \tlse{} with Birch--Murnaghan fits. Squares mark the measured ambient lattices~\cite{Ozer1996,Rajaji2019,Toubektsis1987} at their computed PBE pressure $\Delta P_0$. (b) Bulk modulus compared with experiment~\cite{Rajaji2023}.}
\label{fig:scale}
\end{figure}

The equation-of-state fits give bulk moduli of 38.6~GPa for \tls{} and 33.8~GPa for \tlse{}, close to the measured 37.65 and 35.10~GPa~\cite{Rajaji2023} [Fig.~\ref{fig:scale}(b)]. PBE therefore reproduces the compressibility, and its lattice error reduces to a nearly rigid volume offset. The measured ambient lattices sit at $\Delta P_0=+1.77$~GPa~\cite{Ozer1996} and $+2.01$~GPa~\cite{Rajaji2019} for \tls{} and at $+2.35$~GPa~\cite{Toubektsis1987} for \tlse{} on the PBE scale (1.62--1.65 and 2.32~GPa from the equation of state). The offset alone, however, does not carry the measured cells onto the PBE hydrostatic path: their axial ratio and chalcogen coordinate differ from the path values at the same pressure, and their $s_\Gamma$ is lower by 0.05~eV (\tls{}) and 0.20~eV (\tlse{}) than the path value at $\Delta P_0$. For that reason the comparison with experiment in Sec.~\ref{sec:calib} is made directly at the measured lattices rather than through $\Delta P_0$.

\subsection{PBE phase diagram and symmetry indicators}
\label{sec:phasediagram}

\begin{table*}[!tbp]
\caption{PBE transition pressures (GPa, PBE scale). $P_c$ is the zero of $s_\Gamma$ and $P_F$ the zero of $s_F$, from linear interpolation. ``Interval'' spans the linear, quadratic, and global-fit estimates and all leave-one-out values; ``bracket'' lists the calculated pressures enclosing the sign change. $B_0$ is the Birch--Murnaghan bulk modulus (GPa).}
\label{tab:boundaries}
\begin{ruledtabular}
\begin{tabular}{ccccccccc}
$x$ & $P_c$ & interval & bracket & $P_F$ & interval & bracket & $P_F-P_c$ & $B_0$ \\
\hline
0.00 & $-0.59$ & [$-0.62$, $-0.55$] & [$-0.61$, $0.00$] & $3.62$ & [$3.60$, $3.64$] & [$2.02$, $4.04$] & 4.21 & 38.6 \\
0.20 & $-1.04$ & [$-1.11$, $-0.93$] & [$-2.03$, $0.00$] & $3.21$ & [$3.17$, $3.23$] & [$1.35$, $3.54$] & 4.25 & 37.5 \\
0.50 & $-1.68$ & [$-1.89$, $-1.51$] & [$-2.98$, $-0.04$] & $2.54$ & [$2.45$, $2.62$] & [$0.93$, $3.04$] & 4.22 & 35.6 \\
0.80 & $-1.95$ & [$-2.45$, $-1.77$] & [$-4.01$, $-0.10$] & $1.93$ & [$1.72$, $2.19$] & [$0.50$, $3.22$] & 3.89 & 34.1 \\
1.00 & $-2.18$ & [$-2.40$, $-2.03$] & [$-4.53$, $-1.50$] & $1.49$ & [$1.41$, $1.50$] & [$-0.11$, $1.53$] & 3.67 & 33.8 \\
\end{tabular}
\end{ruledtabular}

\end{table*}

\begin{figure}[!tbp]
\includegraphics[width=\columnwidth]{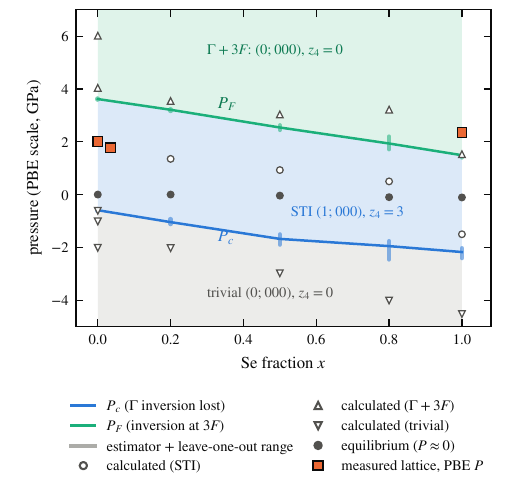}
\caption{PBE composition--pressure phase diagram on the PBE pressure scale. Lines join the interpolated $P_c$ and $P_F$; bars give the interval of Table~\ref{tab:boundaries}. Open symbols are the hydrostatic calculations, labeled by their computed phase; filled circles are the equilibrium structures; squares are the measured ambient lattices at their PBE pressure.}
\label{fig:phasediagram}
\end{figure}

The PBE phase diagram is shown in Fig.~\ref{fig:phasediagram} and Table~\ref{tab:boundaries}. The STI window is 3.7--4.3~GPa wide; with increasing Se content $P_c$ falls from $-0.59$ to $-2.18$~GPa and $P_F$ from 3.62 to 1.49~GPa. The uncertainty intervals, which include every leave-one-out estimate, are 0.04--0.37~GPa wide at the end members and at most 0.68~GPa (for $P_c$ at $x=0.8$, where the bracketing points are 3.9~GPa apart); they are small compared with the systematic offsets discussed below. For \tls{} our boundaries agree with the GGA values of Rajaji \textit{et al.}\ ($-0.4$ and 3.6~GPa)~\cite{Rajaji2019}.

\begin{table}[!tbp]
\caption{Odd-parity occupied Kramers pairs at each TRIM class for the three phases, strong and weak indices, $Z_4$ indicator [Eq.~\eqref{eq:invariants}], and the number $N$ of calculations showing each pattern. No other pattern occurs.}
\label{tab:parity}
\begin{ruledtabular}
\begin{tabular}{lccccccc}
Phase & $\Gamma$ & $Z$ & $F$ ($\times3$) & $L$ ($\times3$) & $(\nu_0;\nu_1\nu_2\nu_3)$ & $z_4$ & $N$ \\
\hline
trivial & 4 & 10 & 4 & 10 & $(0;000)$ & 0 & 11 \\
STI & 5 & 10 & 4 & 10 & $(1;000)$ & 3 & 34 \\
$\Gamma+3F$ & 5 & 10 & 5 & 10 & $(0;000)$ & 0 & 23 \\
\end{tabular}
\end{ruledtabular}

\end{table}

All 68 parity calculations fall into three patterns (Table~\ref{tab:parity}). The trivial phase and the STI differ by one odd-parity pair at $\Gamma$; the compressed phase has one more odd pair at each $F$ point; $Z$ and $L$ never change. Each inversion lowers $\sum_K(n_K^+-n_K^-)$ by 4 and $z_4$ by 1, so the STI has $z_4=3$ and the phase with inversions at $\Gamma$ and the three $F$ points, which we denote $\GF$, has $z_4=0$. Because $Z$ and $L$ carry exactly ten of twenty odd pairs in every calculation, $z_4$ is the same for an inversion center at Tl or at Bi~\cite{SM}.

\subsection{Lattice geometry and the earlier classifications}
\label{sec:geometry}

\begin{figure*}[!tbp]
\includegraphics[width=\textwidth]{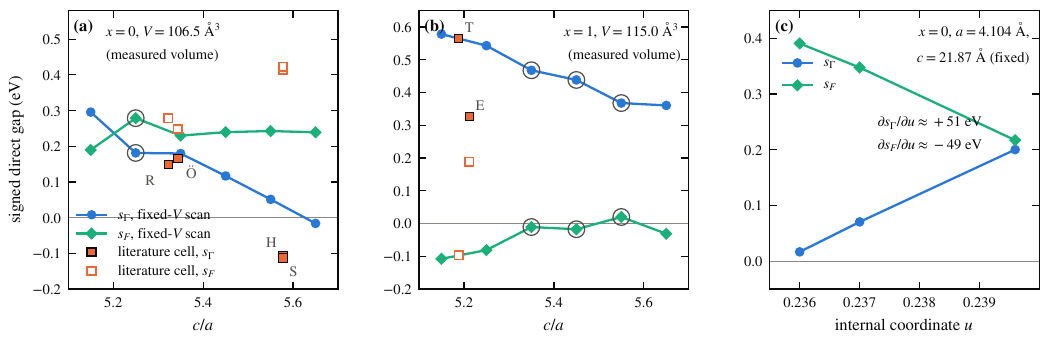}
\caption{Geometry dependence of the band ordering (PBE+SOC). (a), (b) Signed gaps versus $c/a$ at the measured volumes of \tls{} and \tlse{}, with $u$ relaxed. Squares are literature cells at their own volumes: R, Rajaji \textit{et al.}~\cite{Rajaji2019}; \"O, \"Ozer \textit{et al.}~\cite{Ozer1996}; H, Hoang and Mahanti~\cite{Hoang2008}; S, Singh \textit{et al.}~\cite{Singh2012}; T, Toubektsis and Polychroniadis~\cite{Toubektsis1987}; E, Eremeev \textit{et al.}~\cite{Eremeev2011}. Circled points are cells whose $u$ relaxation stopped before convergence. (c) Signed gaps of \tls{} at fixed $a$ and $c$ versus $u$.}
\label{fig:geometry}
\end{figure*}

At the measured volume of \tls{}, raising $c/a$ from 5.15 to 5.65 lowers $s_\Gamma$ from $+0.30$ to $-0.02$~eV while $s_F$ stays near $+0.24$~eV [Fig.~\ref{fig:geometry}(a)]. The chalcogen coordinate acts even more strongly: $\partial s_\Gamma/\partial u\approx+51$~eV and $\partial s_F/\partial u\approx-49$~eV at fixed cell [Fig.~\ref{fig:geometry}(c)], so a change of $u$ by 0.001 (0.02~\AA) moves each gap by about 50~meV.

These sensitivities, together with the volume offset, account for the spread of earlier classifications. The PBE cells of Hoang and Mahanti~\cite{Hoang2008} and Singh \textit{et al.}~\cite{Singh2012}, also used by Lin \textit{et al.}~\cite{Lin2010}, have the PBE volume but $c/a\approx5.58$; recomputed here they give $s_\Gamma=-0.15$ to $-0.11$~eV and $(0;000)$. The measured cells~\cite{Ozer1996,Rajaji2019} ($c/a=5.34$ and 5.32) give $(1;000)$, as found by Zhang \textit{et al.}~\cite{Zhang2015}. Their $u$ relaxations stopped with chalcogen forces of 38 and 117~meV/\AA{}; with the $A_{1g}$ stiffness of 6.13~eV/\AA$^2$ these correspond to $\delta u=+2.8\times10^{-4}$ and $+8.7\times10^{-4}$, and the force-corrected gaps of the two cells agree closely, $s_\Gamma=0.181$ and 0.194~eV and $s_F=0.234$ and 0.235~eV~\cite{SM}. For \tlse{} the measured cell~\cite{Toubektsis1987} (fully converged) gives $s_F=-0.097$~eV and the $\GF$ indices $(0;000)$ [Fig.~\ref{fig:geometry}(b)], as does a Wilson-loop calculation at the thin-film lattice~\cite{SM}, whereas the PBE cells lie inside the STI window. In PBE the earlier calculations thus land on different sides of a transition because they combine different volumes with different $c/a$ and $u$.

\subsection{Experimentally calibrated phase diagram}
\label{sec:calib}

\begin{figure*}[!tbp]
\includegraphics[width=\textwidth]{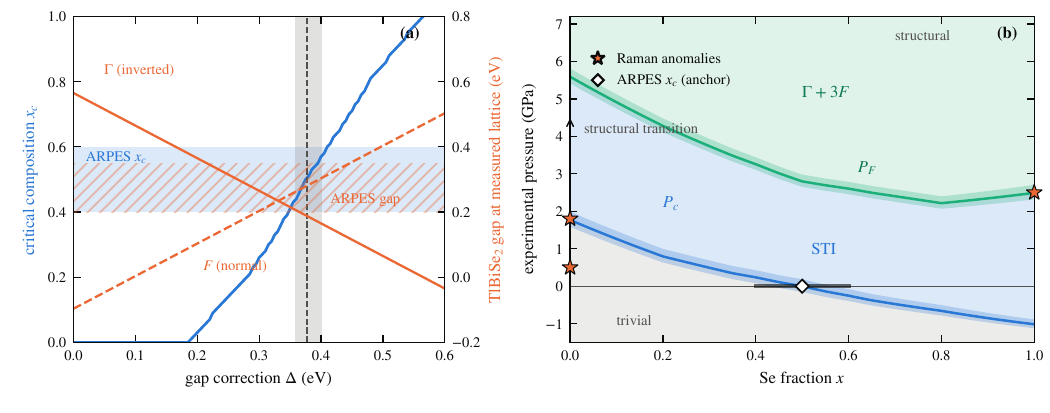}
\caption{Calibration against experiment. (a) Critical composition $x_c$ (left axis) and the inverted $\Gamma$ gap and normal $F$ gap of \tlse{} at its measured lattice (right axis) versus the gap correction $\Delta$. The blue band is the ARPES range $0.4<x_c<0.6$~\cite{Sato2011,Xu2011}, the hatched band the ARPES gap of \tlse{}~\cite{Chen2010,Sato2010}; the gray band and dashed line give $\Delta$ (16th--84th percentile and median). (b) Calibrated phase diagram on the experimental pressure axis. Lines and shading give the median and 16th--84th percentiles of $P_c$ and $P_F$. Stars are the Raman anomalies of \tls{}~\cite{Rajaji2019} and \tlse{}~\cite{Rajaji2023}; arrows mark the structural transitions; the diamond and bar mark the ARPES transition used as the only anchor.}
\label{fig:calib}
\end{figure*}

\begin{table*}[!tbp]
\caption{Calibrated quantities (median and 16th--84th percentile) and experiment. Only the critical composition enters the fit; all other rows are predictions. Gaps refer to the measured lattices.}
\label{tab:calib}
\begin{ruledtabular}
\begin{tabular}{lcc}
Quantity & This work & Experiment \\
\hline
Critical composition $x_c$ (anchor) & $0.4$--$0.6$ & ARPES~\cite{Sato2011,Xu2011} \\
Gap correction $\Delta$ (eV) & $0.377$ [0.358, 0.401] & --- \\
TlBiSe$_2$: inverted gap at $\Gamma$ (eV) & $0.19$ [0.16, 0.21] & $0.20$--$0.35$~\cite{Chen2010,Sato2010} \\
TlBiSe$_2$: normal gap at $F$ (eV) & $0.28$ [0.26, 0.30] & STI ($s_F>0$)~\cite{Sato2010,Kuroda2010} \\
TlBiS$_2$: normal gap at $\Gamma$ (eV) & $0.19$ [0.17, 0.21] & $0.15$~\cite{Xu2011}; $\le 0.3$--$0.4$~\cite{Sato2011} \\
TlBiS$_2$: $\Gamma$ inversion $P_c$ (GPa) & $1.78$ [1.54, 2.06] & $1.8$ (Raman)~\cite{Rajaji2019} \\
TlBiS$_2$: $F$ inversion $P_F$ (GPa) & $5.61$ [5.07, 6.26] & $>4.0$ (structural)~\cite{Rajaji2019} \\
TlBiSe$_2$: $F$ inversion $P_F$ (GPa) & $2.51$ [2.23, 2.84] & $2.5$ (Raman)~\cite{Rajaji2023} \\
\end{tabular}
\end{ruledtabular}

\end{table*}

The PBE diagram classifies every composition as an STI at its measured lattice. The origin is known from many-body perturbation theory: in the band-inversion regime quasiparticle corrections \emph{reduce} the inverted direct gap~\cite{Yazyev2012}, and for \tlse{} the hybrid-functional gap is smaller than the PBE gap at the same structure~\cite{Phutela2022}. The semilocal functional underestimates the energy separation between the cation-$p$ and anion-$p$ manifolds, which overstates an inverted gap and understates a normal one. We represent this error by a single correction $\Delta$ that opens both gaps,
\begin{equation}
s_\Gamma\rightarrow s_\Gamma-\Delta,\qquad s_F\rightarrow s_F+\Delta ,
\label{eq:delta}
\end{equation}
applied at the measured lattices. Using the measured lattices removes the volume, axial-ratio, and $u$ errors of PBE, and thermal expansion is included because the lattices were measured at room temperature. The force-corrected end-member gaps $s_K^{\mathrm{meas}}$ are interpolated across $x$ through the PBE path at the Vegard volume plus a linearly varying geometry residual, and pressure enters through the PBE slopes of Sec.~\ref{sec:pressure}, so that $P_c^{\exp}(x)=[\Delta-s_\Gamma^{\mathrm{meas}}(x)]/(\partial s_\Gamma/\partial P)$ and $P_F^{\exp}(x)=[s_F^{\mathrm{meas}}(x)+\Delta]/|\partial s_F/\partial P|$. The uncertainties are propagated by Monte Carlo sampling of the ARPES range of $x_c$, the spread between the two \tls{} cells, and a 10\% uncertainty of the slopes~\cite{SM}.

The only experimental input is the critical composition, $0.4<x_c<0.6$~\cite{Sato2011,Xu2011}. It fixes $\Delta=0.377$~eV, with a 68\% interval of [0.358, 0.401]~eV [Fig.~\ref{fig:calib}(a)]. All other entries of Table~\ref{tab:calib} are predictions, and each agrees with experiment:
\begin{enumerate}
\item \tlse{} becomes an STI at ambient pressure with an inverted $\Gamma$ gap of 0.19~eV and a normal $F$ gap of 0.28~eV, so that its band edges lie at $\Gamma$. ARPES finds a bulk gap of 0.2--0.35~eV with the band edges around $\Gamma$~\cite{Chen2010,Sato2010}.
\item \tls{} becomes trivial with a normal gap of 0.19~eV, compared with 0.15~eV from ARPES~\cite{Xu2011} and an upper estimate of 0.3--0.4~eV that includes the $k_z$ dispersion of the bulk bands~\cite{Sato2011}.
\item The $\Gamma$ inversion of \tls{} occurs at $P_c^{\exp}=1.78$~GPa [1.54, 2.06], at the 1.8~GPa Raman anomaly~\cite{Rajaji2019}.
\item The $F$ inversion of \tlse{} occurs at $P_F^{\exp}=2.51$~GPa [2.23, 2.84], at the 2.5~GPa Raman anomaly~\cite{Rajaji2023}.
\end{enumerate}
The calibrated diagram [Fig.~\ref{fig:calib}(b)] differs qualitatively from the PBE one. The tensile boundary $P_c$ rises from $-1.0$~GPa at $x=1$ through zero at $x_c$ to $+1.8$~GPa at $x=0$, so that S-rich alloys are trivial at ambient pressure and become STIs under moderate compression. The $\GF$ boundary $P_F$ lies at 2.2--2.8~GPa for $0.5\le x\le1$ and rises to 5.6~GPa at $x=0$, above the structural transition of \tls{} near 4~GPa~\cite{Rajaji2019}; the $\GF$ phase is therefore accessible in Se-rich alloys, most easily near $x\approx0.8$, but not in \tls{}. Two independent pressures, measured in different compounds and assigned to different TRIMs, are reproduced by a correction fitted to neither, which is a stringent test of Eq.~\eqref{eq:delta}.

\subsection{Crystalline topology of the \texorpdfstring{$\Gamma+3F$}{Gamma+3F} phase}
\label{sec:gf}

The $\GF$ phase has $(\nu_0;\nu_1\nu_2\nu_3)=(0;000)$ and $z_4=0$, so its topology, if any, is crystalline. Each of the three vertical mirror planes of $R\bar{3}m$ defines a mirror-invariant momentum plane that contains $\Gamma$, $Z$, one $F$, and one $L$ point. Within this plane the two-fold rotation $C_2=IM$ acts as an in-plane inversion that commutes with the mirror operator, so the parity of the Chern number of each mirror sector equals the product of inversion eigenvalues of that sector over the four in-plane TRIMs~\cite{Teo2008,Fu2007}. Every occupied Kramers pair contributes one state to each sector, and the odd-pair counts of Table~\ref{tab:parity} give $5+10+5+10=30$ in the $\GF$ phase. The mirror Chern number $n_M$ is therefore even; in the STI ($29$) it is odd, as required. Inversion eigenvalues do not fix $n_M$ beyond its parity: the $Z_4$ indicator of $R\bar{3}m$ combines the strong and weak indices only~\cite{Po2017,Khalaf2018,Song2018}. For example, SnTe has $n_M=2$~\cite{Hsieh2012} although its four inversions at the $L$ points leave $z_4=0$.

The SnTe comparison is more than an analogy. The $R\bar{3}m$ cell of $\alloy$ is a rocksalt cell with the two cations ordered in alternating (111) layers. Writing the cation sublattice through fcc primitive vectors $\mathbf f_i=\frac12(-\mathbf a_i+\mathbf a_j+\mathbf a_k)$, the reduced momenta obey $k_i=\kappa_j+\kappa_k$, so that the four $L$ points of the parent rocksalt fold exactly onto $\Gamma$ (the $L$ point along the ordering axis) and the three $F$ points~\cite{SM}. The $\GF$ phase is therefore the cation-ordered descendant of the rocksalt phase with all four $L$ points inverted, the SnTe-class TCI with $|n_M|=2$~\cite{Hsieh2012}. The ordering preserves the three mirrors that contain the $[111]$ axis, and the inverted gaps at $\Gamma$ and $F$ remain open in all our $\GF$ structures, consistent with an adiabatic connection to that phase and with the value $n_M=2$ obtained by Rajaji \textit{et al.}\ for compressed \tls{}~\cite{Rajaji2019}.

\begin{figure}[!tbp]
\includegraphics[width=\columnwidth]{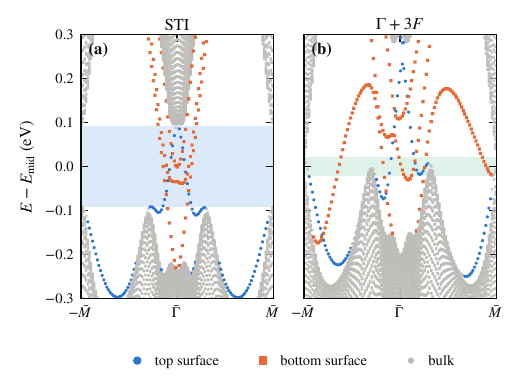}
\caption{Surface-localized states (weight above 0.5 in the outermost three layers) of 60-layer (0001) slabs along the mirror-invariant line $-\bar M$--$\bar\Gamma$--$\bar M$, from the Wannier Hamiltonians of (a) the STI (\tlse{}, PBE equilibrium) and (b) the $\GF$ phase (\tlse{}, measured film lattice, $(0;000)$). Circles and squares mark states on the top and bottom terminations, gray dots bulk-like states; shading marks the bulk gap, and energies are relative to midgap.}
\label{fig:surface}
\end{figure}

The surface spectra are consistent with this assignment (Fig.~\ref{fig:surface}). The STI shows the single Dirac cone at $\bar\Gamma$ on both terminations. In the $\GF$ phase, both terminations host surface bands inside the bulk gap along the mirror line: a Dirac-like state at $\bar\Gamma$ on each surface and, on the bottom termination, a band that disperses from $\bar\Gamma$ toward $\bar M$ and crosses the gap again near $\bar M$, where the three $F$ points project. The bulk gap of this model (37~meV) is comparable to the residual symmetry breaking of its Wannier gauge~\cite{SM}, so the spectra cannot be used to count protected crossings; they show, however, that the $\GF$ phase carries in-gap surface states at both the $\bar\Gamma$ and $\bar M$ projections of its inverted TRIMs. These mirror-line surface states are the observable that distinguishes the $\GF$ phase from a trivial insulator in pressure-dependent photoemission.

\subsection{Lattice dynamics near the tensile boundary}
\label{sec:phonons}

\begin{figure}[!tbp]
\includegraphics[width=\columnwidth]{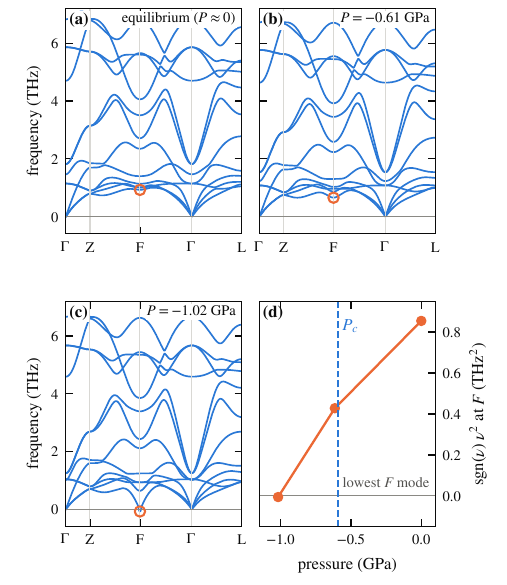}
\caption{Harmonic phonon dispersions of \tls{} (PBE without SOC) for (a) the equilibrium structure and hydrostatically relaxed structures at (b) $-0.61$~GPa and (c) $-1.02$~GPa. Circles mark the lowest mode at $F$; imaginary frequencies are plotted as negative. (d) Signed square of the lowest $F$-point frequency versus pressure; the dashed line marks the PBE $P_c$.}
\label{fig:phonons}
\end{figure}

The equilibrium structures of $x=0$, 0.5, and 1 are dynamically stable~\cite{SM}. In \tls{} under tension the lowest branch at $F$ softens from 0.92~THz at equilibrium to 0.65~THz at $-0.61$~GPa and becomes imaginary at $-1.02$~GPa (Fig.~\ref{fig:phonons}); interpolation of $\nu^2$ places the instability at $-1.01$~GPa on the PBE scale, 0.4~GPa beyond the PBE $P_c$. The PBE tensile transition thus lies within the dynamically stable range. In the calibrated diagram the corresponding transition of \tls{} occurs under compression, where the lattice is stable up to the structural transition near 4~GPa~\cite{Rajaji2019}. A rigidly scaled cell at fixed $c/a$ shows a much stronger instability ($-0.56$~THz at $F$)~\cite{SM}, which again shows that the cell shape must be relaxed.

\section{Discussion}
\label{sec:discussion}

\subsection{Origin and size of the gap correction}

The calibrated correction, $\Delta=0.38$~eV, is of the size expected for the semilocal gap error in narrow-gap heavy-element chalcogenides, and its sign, a reduction of the inverted gap, agrees with quasiparticle calculations in the band-inversion regime~\cite{Yazyev2012} and with the smaller hybrid-functional gap of \tlse{}~\cite{Phutela2022}. Because $\Delta$ is applied at the room-temperature lattices, thermal expansion is already included; electron--phonon renormalization is not. First-principles calculations for this alloy show that phonons promote the topological phase of \tls{} and suppress that of \tlse{} with increasing temperature~\cite{Antonius2016}, and electron--phonon coupling and thermal expansion together shift pressure-driven transitions in related compounds~\cite{BrousseauCouture2020,Monserrat2016}. The fitted $\Delta$ is therefore an effective room-temperature correction; its electronic part is somewhat larger on the S-rich side, where the phonon renormalization acts against it. The uniformity of $\Delta$ between $\Gamma$ and $F$ and across composition is an assumption, but it is tested by four independent observables in Table~\ref{tab:calib}, all reproduced within their uncertainties.

\subsection{Assignment of the Raman anomalies}

The calibrated diagram reassigns the Raman anomalies of \tls{}. The 1.8~GPa anomaly, previously attributed to the $F$ inversion and a TCI phase~\cite{Rajaji2019}, coincides with the calibrated $\Gamma$ inversion, $P_c^{\exp}=1.8$~GPa, which turns trivial \tls{} into an STI. The $F$ inversion of \tls{} lies at 5.6~GPa, above the structural transition, so compressed \tls{} never enters the $\GF$ phase. In uncorrected PBE the $F$ inversion falls at 1.6--2.0~GPa after the $\Delta P_0$ shift; this coincidence is fortuitous, because PBE already places ambient \tls{} in the STI phase. The 0.5~GPa feature lies below the 95\% lower bound of the calibrated $\Gamma$ inversion (1.35~GPa), so it is not a band inversion. A natural alternative is a change of the occupied conduction valleys: as-grown crystals of this family are electron doped, with the Fermi level in the bulk conduction band~\cite{Eguchi2015}, and at the measured lattice the conduction-band minimum at $\Gamma$ lies only 0.02--0.08~eV below that at $F$, with the separation closing at 0.07--0.11~eV/GPa under compression~\cite{SM}. A Lifshitz transition of the doped carriers near 0.2--1.1~GPa would change the electron--phonon damping of the Raman modes without any change of band topology. For \tlse{}, the 2.5~GPa anomaly is the $F$ inversion into the $\GF$ phase, as proposed by Rajaji \textit{et al.}~\cite{Rajaji2023}, and our calibrated pressure reproduces it.

\subsection{Composition, stoichiometry, and disorder}

The calibration treats composition through the VCA, and the explicit S/Se configurations at $x=0.5$ bound the configurational spread of the gaps at $\pm35$~meV, equivalent to $\pm0.1$ in $x_c$. Real crystals are also off-stoichiometric: transport and ARPES samples grown from the stoichiometric melt are Tl$_{1-y}$Bi$_{1+y}$Se$_{2-\delta}$ with $y$ up to 0.06 and $\delta\approx0.3$~\cite{Eguchi2014,Eguchi2015}. Such defects dope the crystals and, near $x_c$, can contribute to the gapped Dirac state observed by ARPES~\cite{Sato2011,Souma2012}; because $\Delta$ is anchored to these same crystals, any average defect shift of the band ordering is absorbed into the calibration. Pressure-dependent ARPES or magneto-optics on Se-rich alloys between 2 and 3~GPa, where the calibrated $\GF$ phase is predicted, would test the crystalline topology directly. The superconducting phases observed above the structural transitions~\cite{Pei2022} lie outside the rhombohedral phase diagram studied here.

\section{Conclusions}
\label{sec:conclusions}

We have mapped the bulk topological phases of $\alloy$ under hydrostatic pressure with all lattice degrees of freedom relaxed and quantified the numerical uncertainty of the PBE boundaries. A single gap correction of 0.38~eV, anchored only to the ARPES critical composition and evaluated at the measured lattices, turns the PBE diagram into an experimentally calibrated one. It reproduces the bulk gaps of both end members and the band-edge location of \tlse{}, and it predicts, without adjustment, the Raman anomalies of \tls{} at 1.8~GPa and of \tlse{} at 2.5~GPa as the $\Gamma$ and $F$ inversions, respectively. \tls{} is a trivial insulator that becomes an STI under pressure and does not reach the $\GF$ phase before its structural transition, whereas Se-rich alloys enter the $\GF$ phase at 2.2--2.8~GPa. That phase has $Z_4=0$, an even mirror Chern number, and the band structure of a cation-ordered SnTe-class TCI, with in-gap surface states on the mirror line. The calibrated diagram provides concrete pressure and composition targets for photoemission under pressure and a benchmark for beyond-DFT calculations of this alloy family.

\begin{acknowledgments}
This research received no specific grant from any funding agency in the public, commercial, or not-for-profit sectors. The authors used Claude (Anthropic) to draft and edit the text of this article and to write the Python scripts that analyze, tabulate, and plot the archived calculation outputs. The authors reviewed and verified all text, scripts, and results and take full responsibility for the content.
\end{acknowledgments}

\section*{Author contributions}
Z.R.: Investigation, Formal analysis, Data curation, Visualization, Writing -- original draft.
M.H.A.: Investigation, Validation, Writing -- review \& editing.
A.H.A.K.: Conceptualization, Methodology, Supervision, Project administration, Writing -- review \& editing.

\section*{Data availability}
The data that support the findings of this article are openly available~\cite{ZenodoPaperA}, including the inputs and outputs of all calculations and the scripts that reproduce every derived number, table, and figure.

\bibliography{paperA}

\end{document}


\raggedbottom

\title{Supplemental Material for ``Composition--pressure topological phase diagram of \texorpdfstring{$\alloy$}{TlBi(S1-xSex)2} calibrated against photoemission: Band inversions at \texorpdfstring{$\Gamma$}{Gamma} and \texorpdfstring{$F$}{F} and the origin of the Raman anomalies''}

\author{Zahra Raeisdanaei\orcid{0009-0002-2655-3941}}
\email{Raeisdanaei.Z@gmail.com}
\affiliation{Department of Physics, University of Tehran, Tehran, Iran}
\author{Mohammad Hossein Amirkhani\orcid{0009-0008-0459-6813}}
\email{Mohammad.H.Amirkhani@gmail.com}
\affiliation{Department of Physics, Iran University of Science and Technology, Tehran, Iran}
\author{Amirhossein Ahmadkhan Kordbacheh\orcid{0000-0002-3888-0731}}
\email[Contact author: ]{AKordbacheh@iust.ac.ir}
\affiliation{Department of Physics, Iran University of Science and Technology, Tehran, Iran}

\maketitle

Here we document the numerical settings and every calculation and analysis behind the main text. All values in the tables are generated by the scripts of the data deposit~\cite{ZenodoPaperA} directly from the archived Quantum ESPRESSO, Wannier90, WannierTools, and Phonopy outputs. We use the signed gaps of main-text Eq.~(2): $s_\Gamma>0$ means that $\Gamma$ is inverted, and $s_F>0$ that the $F$ points have normal ordering. Pressures are on the PBE scale unless stated as experimental.

\tableofcontents
\clearpage

\section{Convergence of the plane-wave basis and \texorpdfstring{$k$}{k} mesh}

\begin{figure}[htbp]
\includegraphics[width=0.96\textwidth]{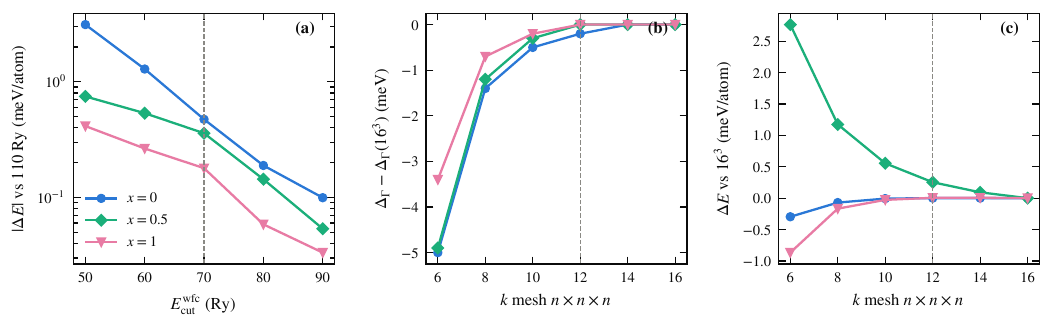}
\caption{(a) Total energy relative to 110~Ry versus wave-function cutoff ($8^3$ mesh). (b) Direct gap at $\Gamma$ and (c) total energy relative to the $16^3$ mesh versus $k$ mesh. Dashed lines mark the production settings.}
\label{fig:conv}
\end{figure}

Figure~\ref{fig:conv} shows the convergence of the total energy and the gap for $x=0$, 0.5, and 1, evaluated at fixed test geometries (the measured lattice with $u=0.237$ for $x=0$ and the corresponding cells for $x=0.5$ and 1). At the production cutoff of 70~Ry the total energy differs from the 110~Ry value by at most 0.47~meV/atom and the direct gap at $\Gamma$ by at most 0.2~meV. At the production $12\times12\times12$ mesh the total energy is within 0.26~meV/atom and the direct gap at $\Gamma$ within 0.2~meV of the $16\times16\times16$ result. The pressure is converged to better than 0.01~GPa with respect to the cutoff.

\section{Equilibrium electronic structure}

\begin{figure}[htbp]
\includegraphics[width=\textwidth]{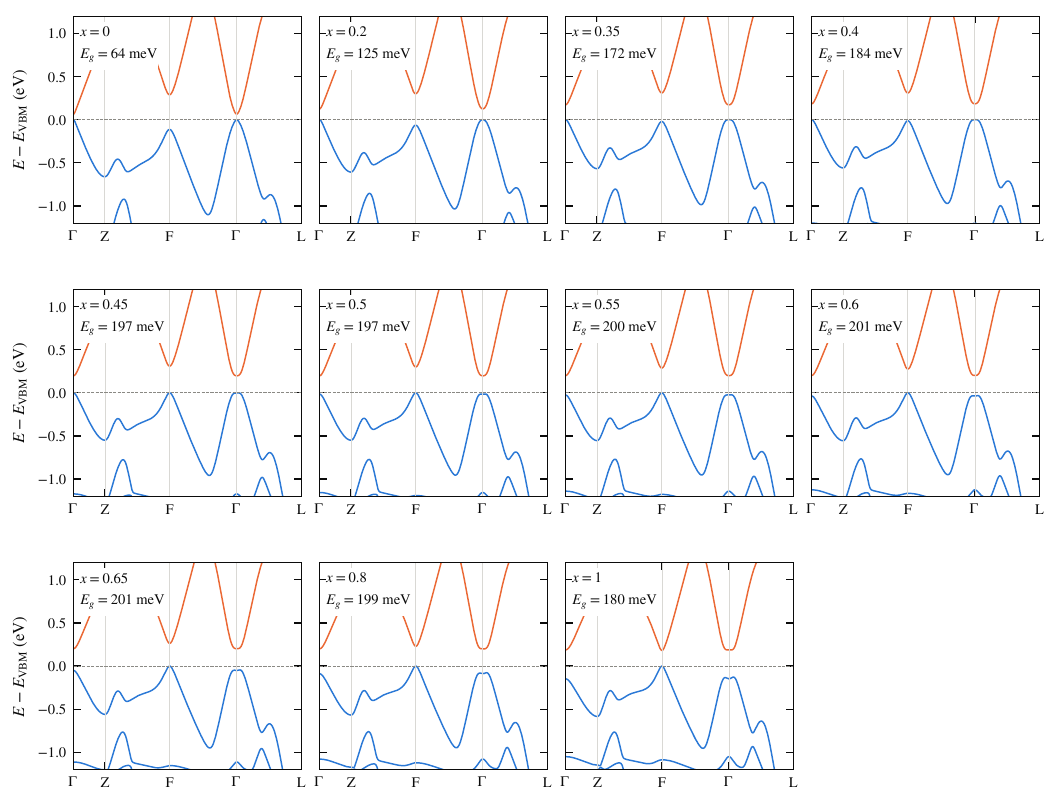}
\caption{PBE+SOC band structures at the eleven equilibrium geometries, referenced to the valence-band maximum. $E_g$ is the fundamental gap.}
\label{fig:bandsall}
\end{figure}

Figure~\ref{fig:bandsall} shows the PBE+SOC bands of all eleven equilibrium compositions, and Table~\ref{tab:gamma} the orbital composition of the band edges at $\Gamma$. At every composition the highest valence Kramers pair is dominated by Bi-$6p$ and the lowest conduction pair by chalcogen-$p$, the signature of the inversion; without SOC the characters are exchanged. Projections are listed where the projected norm exceeds 0.97.

\begin{table}[htbp]
\caption{Orbital character (\%) of the highest valence (VB) and lowest conduction (CB) Kramers pairs at $\Gamma$ with SOC. $X$ denotes the virtual chalcogen.}
\label{tab:gamma}
\begin{ruledtabular}
\begin{tabular}{cccccccc}
$x$ & VB: Bi-$p$ & VB: Tl-$p$ & VB: $X$-$p$ & VB: $X$-$s$ & CB: Bi-$p$ & CB: Tl-$s$ & CB: $X$-$p$ \\
\hline
0.00 & 55 & 13 & 18 & 14 & 0 & 20 & 70 \\
0.20 & 55 & 14 & 19 & 13 & 0 & 20 & 70 \\
0.35 & 54 & 14 & 19 & 13 & 0 & 20 & 70 \\
0.40 & 54 & 14 & 19 & 13 & 0 & 20 & 70 \\
0.45 & 53 & 14 & 20 & 13 & 0 & 20 & 70 \\
0.50 & 53 & 14 & 20 & 13 & 0 & 20 & 70 \\
0.55 & 53 & 14 & 20 & 13 & 0 & 21 & 70 \\
0.60 & 53 & 14 & 20 & 13 & 0 & 21 & 70 \\
0.65 & 53 & 15 & 21 & 12 & 0 & 21 & 70 \\
0.80 & 52 & 15 & 21 & 12 & 0 & 21 & 70 \\
1.00 & 51 & 15 & 22 & 12 & 0 & 21 & 70 \\
\end{tabular}
\end{ruledtabular}

\end{table}

\section{Wannier models and Wilson loops}

\begin{figure}[htbp]
\includegraphics[width=\textwidth]{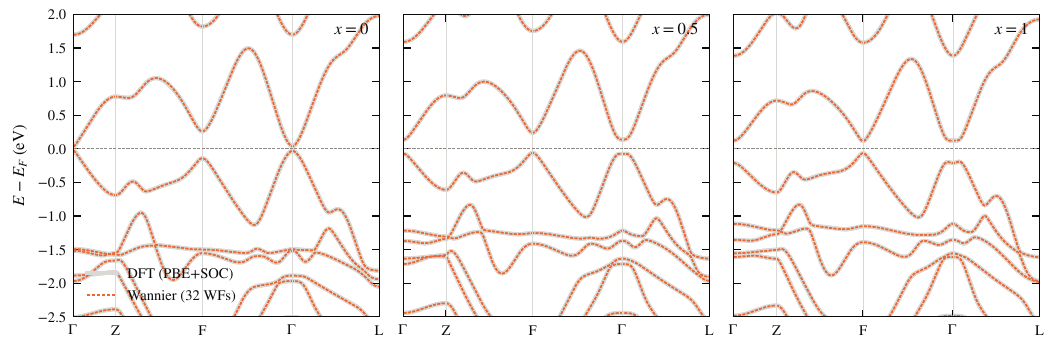}
\caption{DFT (thick gray) and Wannier-interpolated (dashed) PBE+SOC bands for $x=0$, 0.5, and 1.}
\label{fig:wannier}
\end{figure}

\begin{figure}[htbp]
\includegraphics[width=\textwidth]{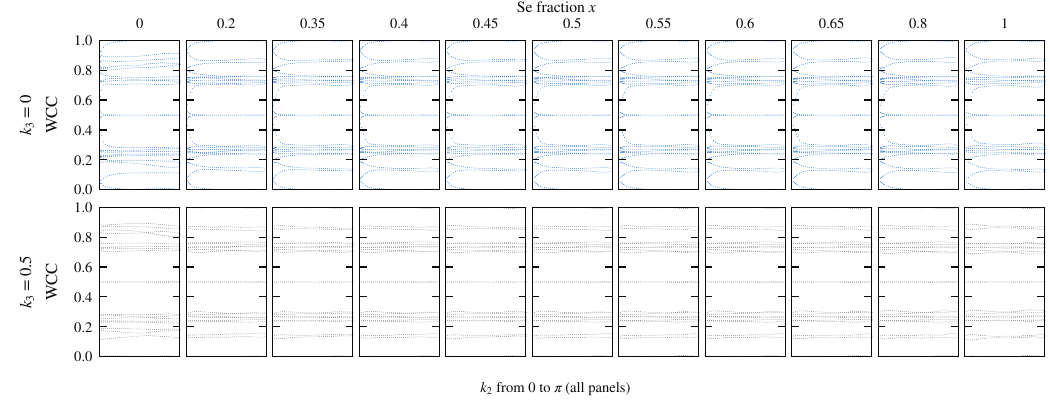}
\caption{Wannier-charge-center flows on the $k_3=0$ (top) and $k_3=\frac12$ (bottom) planes for all eleven compositions.}
\label{fig:wccall}
\end{figure}

The Wannier models use 32 spinor Wannier functions ($s$ and $p$ projections on all four sites), 60 bands, an $8\times8\times8$ mesh, and an inner (frozen) window enclosing the band edges. Figure~\ref{fig:wannier} compares interpolated and DFT bands, and Table~\ref{tab:wannier} lists the total spread, the maximum deviation from DFT within $\pm0.3$, $\pm0.5$, and $\pm1.5$~eV of the gap, and the number of points of a dense grid at which the Wannier gap falls below 10~meV; this number is zero for every equilibrium model. Figure~\ref{fig:wccall} shows the Wannier-charge-center flows of all compositions; the plane invariants are $(1,0)$ for every pair of planes.

\begin{table}[htbp]
\caption{Quality of the equilibrium Wannier models: total spread $\Omega$, maximum deviation (meV) from DFT within the indicated windows, and number of grid points with a Wannier gap below 10~meV.}
\label{tab:wannier}
\begin{ruledtabular}
\begin{tabular}{cccccc}
$x$ & $\Omega$ (\AA$^2$) & $\pm0.3$ eV & $\pm0.5$ eV & $\pm1.5$ eV & $N_{\mathrm{gap}<10\,\mathrm{meV}}$ \\
\hline
0.00 & 95.8 & 6.4 & 9.0 & 9.0 & 0 \\
0.20 & 96.5 & 6.3 & 8.0 & 8.0 & 0 \\
0.35 & 96.9 & 5.1 & 6.9 & 6.9 & 0 \\
0.40 & 97.0 & 5.1 & 5.7 & 5.7 & 0 \\
0.45 & 97.4 & 5.3 & 5.6 & 5.6 & 0 \\
0.50 & 97.7 & 4.5 & 5.8 & 5.8 & 0 \\
0.55 & 97.5 & 5.5 & 5.7 & 5.7 & 0 \\
0.60 & 97.9 & 4.2 & 4.3 & 4.6 & 0 \\
0.65 & 98.2 & 5.2 & 5.6 & 5.6 & 0 \\
0.80 & 97.9 & 6.7 & 6.7 & 6.7 & 0 \\
1.00 & 99.1 & 6.8 & 6.8 & 6.8 & 0 \\
\end{tabular}
\end{ruledtabular}

\end{table}

\paragraph*{Measured lattices.} A Wannier model of \tlse{} at the thin-film lattice ($a=4.24$~\AA, $c=22.33$~\AA, relaxed $u=0.2423$), built on a $10\times10\times10$ mesh, gives $(0;000)$ from Wilson loops, in agreement with the parity result. Its bulk gap is 37~meV; the model reproduces DFT within 2.4~meV in a $\pm0.5$~eV window around the gap and within 23~meV at $+1.5$~eV, and it was accepted under a near-gap criterion fixed before any invariant was computed. For \tls{} at an earlier reference lattice ($a=4.1041$~\AA, $c=21.872$~\AA, $u=0.2383$) the parity analysis gives $(1;000)$; the Wannier model of that lattice has eight grid points with gaps below 10~meV and is therefore not used.

\section{Explicit supercells versus the virtual-crystal approximation}

Table~\ref{tab:sqs} compares the $x=0.50$ virtual crystal with three 16-atom cells in which four S and four Se atoms are layered, mixed, or clustered, at the VCA lattice and ionic positions. Their fundamental gaps, 147--216~meV, bracket the VCA value of 197~meV. With the composition derivative of $s_\Gamma^{\mathrm{meas}}$ near $x=0.5$ (about 0.32~eV per unit $x$), the configurational spread of $\pm35$~meV corresponds to $\pm0.1$ in the critical composition.

\begin{table}[htbp]
\caption{Fundamental and smallest direct gaps of explicit S/Se arrangements at $x=0.50$ compared with the VCA.}
\label{tab:sqs}
\begin{ruledtabular}
\begin{tabular}{lcc}
Model & $E_g$ (meV) & $E_g^{\mathrm{dir}}$ (meV) \\
\hline
layered & 216.1 & 216.1 \\
mixed & 147.4 & 147.4 \\
clustered & 174.5 & 189.2 \\
VCA & 197.2 & 210.9 \\
\end{tabular}
\end{ruledtabular}

\end{table}

\section{Hydrostatic calculations and boundary uncertainty}

\begin{figure}[htbp]
\includegraphics[width=\textwidth]{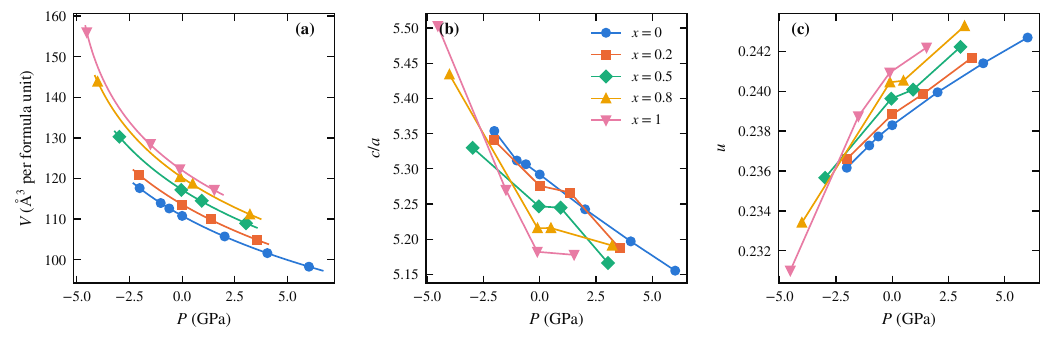}
\caption{(a) Volume per formula unit versus pressure with Birch--Murnaghan fits, (b) axial ratio $c/a$, and (c) chalcogen coordinate $u$ along the hydrostatic paths.}
\label{fig:hydstruct}
\end{figure}

Table~\ref{tab:hyd} lists all 18 hydrostatic calculations. The column ``vc-relax'' gives the termination status of the variable-cell optimization and $F_{\mathrm{tot}}$ the final total force ($10^{-3}$~Ry/bohr). Eleven further relaxations prepared for the series were not run and are not used. Figure~\ref{fig:hydstruct} shows the volume, axial ratio, and internal coordinate along the hydrostatic paths, and Table~\ref{tab:eos} gives the Birch--Murnaghan fits.

\paragraph*{Boundary estimators.} Besides linear interpolation between the bracketing points, $P_c$ and $P_F$ were obtained from a quadratic fit $s(P)$ to all points of a composition and from a global fit of $s_K(x,P)$ with terms $1$, $x$, $x^2$, $P$, $xP$, and $P^2$ to all 23 points (bootstrap 68\% intervals in the deposit). In the leave-one-out test each calculated point is removed in turn and both the linear and the quadratic zero are recomputed. The intervals in main-text Table~II span all of these values. The largest interval, 0.68~GPa for $P_c$ at $x=0.8$, reflects the 3.9~GPa spacing of the bracketing points at that composition.

\paragraph*{Residual forces.} The largest final total force on the hydrostatic path, $1.3\times10^{-3}$~Ry/bohr (0.033~eV/\AA), corresponds to $|\delta u|\le2.9\times10^{-4}$ (Sec.~\ref{sec:forces}) and to $|\delta s_\Gamma|,|\delta s_F|\le15$~meV, i.e., at most 0.14~GPa on the boundaries.

\begin{table*}[htbp]
\caption{Hydrostatic PBE+SOC calculations. $P_{\mathrm t}$: target pressure; $P$: final self-consistent pressure (GPa). $a$, $c$ in \AA{} (hexagonal setting), $V$ in \AA$^3$ per formula unit, signed gaps in meV.}
\label{tab:hyd}
\footnotesize
\begin{ruledtabular}
\begin{tabular}{ccccccccccccc}
$x$ & $P_{\mathrm{t}}$ & $P$ & $a$ & $c$ & $u$ & $V$ & $s_\Gamma$ & $s_F$ & $\mathbb{Z}_2$ & $z_4$ & vc-relax & $F_{\mathrm{tot}}$ \\
\hline
0.00 & $-2.0$ & $-2.017$ & 4.2379 & 22.689 & 0.2362 & 117.63 & $-171.9$ & $638.0$ & $(0;000)$ & 0 & yes & 0.21 \\
0.00 & $-1.0$ & $-1.017$ & 4.2043 & 22.332 & 0.2373 & 113.95 & $-47.8$ & $520.1$ & $(0;000)$ & 0 & yes & 0.10 \\
0.00 & $-0.6$ & $-0.614$ & 4.1892 & 22.230 & 0.2377 & 112.62 & $-2.5$ & $471.0$ & $(0;000)$ & 0 & yes & 0.11 \\
0.00 & $2.0$ & $2.017$ & 4.1186 & 21.592 & 0.2399 & 105.73 & $274.1$ & $175.4$ & $(1;000)$ & 3 & yes & 0.24 \\
0.00 & $4.0$ & $4.044$ & 4.0764 & 21.185 & 0.2414 & 101.62 & $475.2$ & $-46.6$ & $(0;000)$ & 0 & yes & 0.45 \\
0.00 & $6.0$ & $6.017$ & 4.0420 & 20.838 & 0.2427 & 98.28 & $662.4$ & $-257.4$ & $(0;000)$ & 0 & yes & 0.15 \\
0.20 & $-2.0$ & $-2.027$ & 4.2800 & 22.856 & 0.2366 & 120.86 & $-117.7$ & $611.8$ & $(0;000)$ & 0 & yes & 0.25 \\
0.20 & $1.5$ & $1.352$ & 4.1661 & 21.940 & 0.2398 & 109.93 & $248.4$ & $221.7$ & $(1;000)$ & 3 & step limit & 0.70 \\
0.20 & $3.5$ & $3.545$ & 4.1222 & 21.383 & 0.2417 & 104.89 & $491.3$ & $-39.7$ & $(0;000)$ & 0 & yes & 0.46 \\
0.50 & $-3.0$ & $-2.979$ & 4.3912 & 23.404 & 0.2357 & 130.28 & $-167.5$ & $690.1$ & $(0;000)$ & 0 & step limit & 0.19 \\
0.50 & $1.0$ & $0.929$ & 4.2291 & 22.181 & 0.2401 & 114.52 & $283.9$ & $214.8$ & $(1;000)$ & 3 & SCF failed & 0.81 \\
0.50 & $3.0$ & $3.035$ & 4.1806 & 21.598 & 0.2422 & 108.97 & $534.6$ & $-65.8$ & $(0;000)$ & 0 & yes & 0.37 \\
0.80 & $-4.0$ & $-4.010$ & 4.5095 & 24.505 & 0.2334 & 143.85 & $-320.3$ & $804.2$ & $(0;000)$ & 0 & yes & 0.28 \\
0.80 & $0.5$ & $0.500$ & 4.2880 & 22.366 & 0.2405 & 118.72 & $324.0$ & $188.2$ & $(1;000)$ & 3 & BFGS stalled & 1.21 \\
0.80 & $3.5$ & $3.218$ & 4.2014 & 21.810 & 0.2433 & 111.14 & $618.3$ & $-168.4$ & $(0;000)$ & 0 & SCF failed & 1.29 \\
1.00 & $-4.5$ & $-4.526$ & 4.6136 & 25.388 & 0.2310 & 155.99 & $-434.0$ & $848.2$ & $(0;000)$ & 0 & yes & 0.04 \\
1.00 & $-1.5$ & $-1.502$ & 4.3870 & 23.119 & 0.2387 & 128.45 & $124.4$ & $410.8$ & $(1;000)$ & 3 & yes & 0.00 \\
1.00 & $1.5$ & $1.527$ & 4.2798 & 22.160 & 0.2422 & 117.17 & $490.9$ & $-4.0$ & $(0;000)$ & 0 & yes & 0.04 \\
\end{tabular}
\end{ruledtabular}

\end{table*}

\begin{table}[htbp]
\caption{Third-order Birch--Murnaghan parameters (statistical uncertainty of $B_0$ in units of the last digit). The measured bulk moduli are 37.65~GPa (\tls{}) and 35.10~GPa with $B_0'=4.6$ (\tlse{})~\cite{Rajaji2023}.}
\label{tab:eos}
\begin{ruledtabular}
\begin{tabular}{cccc}
$x$ & $V_0$ (\AA$^3$) & $B_0$ (GPa) & $B_0^{\prime}$ \\
\hline
0.00 & 110.81 & 38.6(1) & 4.35 \\
0.20 & 113.61 & 37.5(4) & 4.28 \\
0.50 & 117.22 & 35.6(8) & 4.38 \\
0.80 & 120.21 & 34.1(9) & 4.73 \\
1.00 & 122.00 & 33.8(9) & 4.97 \\
\end{tabular}
\end{ruledtabular}

\end{table}

\section{Fixed-cell calculations}

Table~\ref{tab:fixed} lists the calculations at literature lattices and the fixed-volume $c/a$ scans; $u$ was relaxed at fixed $a$ and $c$ except where noted ``fixed''. The fixed-volume scans use the measured volumes of \tls{} (106.5~\AA$^3$) and \tlse{} (115.0~\AA$^3$). The pressure $P$ of each cell is its mean stress.

\begin{table*}[htbp]
\caption{Fixed-cell PBE+SOC calculations. $a$, $c$ in \AA, $V$ in \AA$^3$ per formula unit, $P$ in GPa, signed gaps in meV.}
\label{tab:fixed}
\footnotesize
\begin{ruledtabular}
\begin{tabular}{clcccccccccc}
$x$ & Cell & $a$ & $c$ & $c/a$ & $u$ & $V$ & $P$ & $s_\Gamma$ & $s_F$ & $\mathbb{Z}_2$ & $u$ conv. \\
\hline
0.00 & \"Ozer et al. (1996), bulk XRD & 4.1040 & 21.930 & 5.344 & 0.2392 & 106.6 & $1.77$ & $167$ & $248$ & $(1;000)$ & no \\
0.00 & Rajaji et al. (2019), XRD & 4.1083 & 21.866 & 5.322 & 0.2386 & 106.5 & $2.01$ & $149$ & $278$ & $(1;000)$ & no \\
0.00 & Hoang and Mahanti (2008), PBE & 4.0960 & 22.845 & 5.577 & 0.2377 & 110.6 & $0.24$ & $-106$ & $415$ & $(0;000)$ & yes \\
0.00 & Singh et al. (2012), PBE ($u$ relaxed here) & 4.0985 & 22.860 & 5.578 & 0.2376 & 110.8 & $0.17$ & $-113$ & $423$ & $(0;000)$ & yes \\
0.00 & Singh et al. (2012), PBE (their $u$) & 4.0985 & 22.860 & 5.578 & 0.2368 & 110.8 & $0.42$ & $-153$ & $457$ & $(0;000)$ & fixed \\
1.00 & Toubektsis and Polychroniadis (1987), bulk XRD & 4.2500 & 22.050 & 5.188 & 0.2428 & 115.0 & $2.35$ & $565$ & $-97$ & $(0;000)$ & yes \\
1.00 & Eremeev et al. (2011), PBE (their $u$) & 4.3240 & 22.537 & 5.212 & 0.2406 & 121.6 & $0.18$ & $327$ & $189$ & $(1;000)$ & fixed \\
0.00 & fixed-$V$ scan & 4.1536 & 21.391 & 5.150 & 0.2399 & 106.5 & $1.57$ & $296$ & $190$ & $(1;000)$ & yes \\
0.00 & fixed-$V$ scan & 4.1271 & 21.667 & 5.250 & 0.2385 & 106.5 & $1.94$ & $181$ & $279$ & $(1;000)$ & no \\
0.00 & fixed-$V$ scan & 4.1012 & 21.942 & 5.350 & 0.2395 & 106.5 & $1.73$ & $180$ & $230$ & $(1;000)$ & yes \\
0.00 & fixed-$V$ scan & 4.0760 & 22.214 & 5.450 & 0.2392 & 106.5 & $1.79$ & $117$ & $240$ & $(1;000)$ & yes \\
0.00 & fixed-$V$ scan & 4.0514 & 22.485 & 5.550 & 0.2390 & 106.5 & $1.84$ & $51$ & $243$ & $(1;000)$ & yes \\
0.00 & fixed-$V$ scan & 4.0273 & 22.754 & 5.650 & 0.2388 & 106.5 & $1.88$ & $-16$ & $239$ & $(0;000)$ & yes \\
1.00 & fixed-$V$ scan & 4.2605 & 21.942 & 5.150 & 0.2429 & 115.0 & $2.32$ & $578$ & $-108$ & $(0;000)$ & yes \\
1.00 & fixed-$V$ scan & 4.2333 & 22.225 & 5.250 & 0.2427 & 115.0 & $2.39$ & $543$ & $-81$ & $(0;000)$ & yes \\
1.00 & fixed-$V$ scan & 4.2067 & 22.506 & 5.350 & 0.2416 & 115.0 & $2.69$ & $468$ & $-11$ & $(0;000)$ & no \\
1.00 & fixed-$V$ scan & 4.1808 & 22.786 & 5.450 & 0.2417 & 115.0 & $2.64$ & $438$ & $-17$ & $(0;000)$ & no \\
1.00 & fixed-$V$ scan & 4.1556 & 23.063 & 5.550 & 0.2409 & 115.0 & $2.84$ & $368$ & $20$ & $(1;000)$ & no \\
1.00 & fixed-$V$ scan & 4.1309 & 23.340 & 5.650 & 0.2416 & 115.0 & $2.61$ & $360$ & $-31$ & $(0;000)$ & yes \\
\end{tabular}
\end{ruledtabular}

\end{table*}

\section{Residual-force corrections of the measured lattices}
\label{sec:forces}

At fixed cell the chalcogen coordinate $u$ is the displacement pattern of the $A_{1g}$ mode, in which the two chalcogens move in opposite directions along the threefold axis. Its stiffness per chalcogen, $k_{A_{1g}}=m_X\omega_{A_{1g}}^2$, follows from the archived Phonopy force constants and is 6.13, 5.76, and 5.44~eV/\AA$^2$ for $x=0$, 0.5, and 1; it does not depend on the mass assigned to the virtual chalcogen. A residual force $F_z$ on the chalcogen at $+u$ corresponds to $\delta u=F_z/(k_{A_{1g}}\,c)$ and to gap changes $\delta s_K=(\partial s_K/\partial u)\,\delta u$, with $\partial s_\Gamma/\partial u=50.9$~eV and $\partial s_F/\partial u=-48.7$~eV from the fixed-$u$ series of \tls{}. Table~\ref{tab:forces} lists the corrections of the measured cells used in the calibration. After correction the two \tls{} cells agree to 12~meV in $s_\Gamma$ and 1~meV in $s_F$.

\begin{table}[htbp]
\caption{Residual chalcogen forces, implied change of $u$, and raw and corrected signed gaps (eV) of the measured lattices.}
\label{tab:forces}
\begin{ruledtabular}
\begin{tabular}{lcccccc}
Cell & $F_z$ (meV/\AA) & $\delta u$ ($10^{-4}$) & $s_\Gamma$ & $s_\Gamma^{\mathrm{corr}}$ & $s_F$ & $s_F^{\mathrm{corr}}$ \\
\hline
TlBiS$_2$, Ref.~\cite{Ozer1996} & 38.1 & 2.83 & 0.167 & 0.181 & $0.248$ & $0.234$ \\
TlBiS$_2$, Ref.~\cite{Rajaji2019} & 117.1 & 8.74 & 0.149 & 0.194 & $0.278$ & $0.235$ \\
TlBiSe$_2$, Ref.~\cite{Toubektsis1987} & 0.0 & 0.00 & 0.565 & 0.565 & $-0.097$ & $-0.097$ \\
\end{tabular}
\end{ruledtabular}

\end{table}

\section{Calibration procedure}
\label{sec:calib}

\paragraph*{Measured-lattice gaps across composition.} For the end members we use the force-corrected gaps of the measured cells (Table~\ref{tab:forces}; mean of the two \tls{} cells). For intermediate $x$ the measured lattice is interpolated by Vegard's law in volume, $V(x)=(1-x)V_{\mathrm S}+xV_{\mathrm{Se}}$. Its PBE pressure $\Delta P_0(x)$ follows from the Birch--Murnaghan parameters interpolated in $x$ (1.64~GPa at $x=0$, 2.32~GPa at $x=1$), and the gaps are
\begin{equation}
s_K^{\mathrm{meas}}(x)=s_K^{\mathrm{eq}}(x)+\frac{\partial s_K}{\partial P}(x)\,\Delta P_0(x)+g_K(x),
\end{equation}
where $s_K^{\mathrm{eq}}$ are the equilibrium gaps of main-text Table~I and $g_K(x)$ is a geometry residual interpolated linearly between its end-member values, $g_\Gamma=-0.052$ and $-0.200$~eV and $g_F=+0.013$ and $-0.015$~eV. The residual accounts for the difference in $c/a$ and $u$ between the measured cells and the PBE path at the same pressure (main-text Sec.~III~C).

\paragraph*{Correction and boundaries.} With main-text Eq.~(3), the critical composition is the root of $s_\Gamma^{\mathrm{meas}}(x)=\Delta$, and the boundaries on the experimental pressure axis are $P_c^{\exp}(x)=[\Delta-s_\Gamma^{\mathrm{meas}}(x)]/(\partial s_\Gamma/\partial P)$ and $P_F^{\exp}(x)=[s_F^{\mathrm{meas}}(x)+\Delta]/|\partial s_F/\partial P|$. The pressure derivatives are those of main-text Sec.~III~B, interpolated in $x$.

\paragraph*{Uncertainty.} In each of 20\,000 Monte Carlo samples, $x_c$ is drawn uniformly from the ARPES range $0.4<x_c<0.6$~\cite{Sato2011,Xu2011}; the \tls{} measured-lattice gaps are drawn from normal distributions with the half-difference of the two cells as standard deviation; and all pressure derivatives are scaled by a common factor drawn from a normal distribution of width 10\%. Each sample yields $\Delta$ and all predicted quantities. The median and the 16th and 84th percentiles are given in main-text Table~IV and the 2.5th and 97.5th percentiles in the deposit. The 95\% interval of the $\Gamma$ inversion pressure of \tls{} is 1.35--2.37~GPa, and that of the $F$ inversion of \tlse{} 2.01--3.22~GPa.

\paragraph*{Independence of the tests.} The calibration uses only $x_c$. The experimental gaps, the Raman pressures, and the band-edge location do not enter and are therefore independent tests. Because $s_\Gamma$ and $s_F$ are nearly linear in pressure (main-text Fig.~3), the linear extrapolation over the 2--3~GPa needed for the predictions contributes less than 0.1~GPa.

\section{Band edges and conduction valleys}

Table~\ref{tab:edges} lists the valence- and conduction-band energies at $\Gamma$ and $F$ for the \tls{} hydrostatic path and the measured cells. At the measured lattices the conduction-band minimum at $\Gamma$ lies 0.020 (\"Ozer cell) and 0.075~eV (Rajaji cell) below that at $F$, and along the hydrostatic path $E_c(\Gamma)-E_c(F)$ increases at 0.07--0.11~eV/GPa. In PBE, electron-doped crystals therefore change the valley occupied by their carriers at 0.2--1.1~GPa, below any band inversion.

\begin{table}[htbp]
\caption{Band-edge energies (eV, relative to each calculation's own reference) at $\Gamma$ and $F$ for \tls{}: valence (VB) and conduction (CB) edges, their differences, and the location of the band extrema among the TRIMs.}
\label{tab:edges}
\begin{ruledtabular}
\begin{tabular}{lcccccccc}
Structure & VB($\Gamma$) & VB($F$) & CB($\Gamma$) & CB($F$) & $\Delta$CB & $\Delta$VB & VBM & CBM \\
\hline
measured, Ref.~\cite{Ozer1996} & 8.376 & 8.314 & 8.542 & 8.562 & $-0.020$ & $0.061$ & $\Gamma$ & $\Gamma$ \\
measured, Ref.~\cite{Rajaji2019} & 8.374 & 8.320 & 8.523 & 8.598 & $-0.075$ & $0.054$ & $\Gamma$ & $\Gamma$ \\
PBE equilibrium & 7.805 & 7.692 & 7.868 & 8.093 & $-0.225$ & $0.113$ & $\Gamma$ & $\Gamma$ \\
hydrostatic, $P=-2.02$~GPa & 6.898 & 6.732 & 7.070 & 7.370 & $-0.300$ & $0.166$ & $\Gamma$ & $\Gamma$ \\
hydrostatic, $P=-1.02$~GPa & 7.399 & 7.231 & 7.446 & 7.751 & $-0.304$ & $0.168$ & $\Gamma$ & $\Gamma$ \\
hydrostatic, $P=-0.61$~GPa & 7.594 & 7.420 & 7.597 & 7.891 & $-0.295$ & $0.174$ & $\Gamma$ & $\Gamma$ \\
hydrostatic, $P=2.02$~GPa & 8.411 & 8.510 & 8.685 & 8.686 & $0.000$ & $-0.099$ & $F$ & $\Gamma$ \\
hydrostatic, $P=4.04$~GPa & 8.947 & 9.209 & 9.422 & 9.255 & $0.167$ & $-0.261$ & $F$ & $F$ \\
hydrostatic, $P=6.02$~GPa & 9.414 & 9.664 & 10.077 & 9.922 & $0.155$ & $-0.250$ & $F$ & $F$ \\
\end{tabular}
\end{ruledtabular}

\end{table}

\section{Parity record, \texorpdfstring{$Z_4$}{Z4} indicator, and mirror Chern number}

\paragraph*{Parity record.} The deposited file \texttt{parity\_all.csv} lists, for each of the 68 parity calculations, the numbers of occupied and odd-parity Kramers pairs at $\Gamma$, $Z$, $F$, and $L$, together with $\nu_0$, the weak indices, $z_4$, and the signed gaps. These comprise 18 hydrostatic, 19 fixed-cell, 4 end-member equilibrium and measured-lattice, 3 fixed-$u$, and 24 rigid-scaling calculations. The weak indices vanish in all cases. With 20 occupied pairs at each TRIM, $z_4=80-\sum_K m_K N^-_K\pmod 4$, where $N^-_K$ is the number of odd pairs and $m_K=1,1,3,3$ for $\Gamma$, $Z$, $F$, $L$. The trivial pattern gives $80-56=24\equiv0$, the STI $80-57=23\equiv3$, and $\GF$ $80-60=20\equiv0$.

\paragraph*{Choice of inversion center.} Moving the inversion center from Tl to Bi, a shift by $\boldsymbol\tau=\frac12(\mathbf a_1+\mathbf a_2+\mathbf a_3)$, multiplies the parities at TRIM $\mathbf K$ by $e^{-2i\mathbf K\cdot\boldsymbol\tau}$, which is $-1$ at $Z$ and $L$ and $+1$ at $\Gamma$ and $F$. This exchanges $n_K^+$ and $n_K^-$ at $Z$ and $L$ and leaves $z_4$ unchanged, because exactly 10 of the 20 occupied pairs are odd at $Z$ and at every $L$ point in all calculations.

\paragraph*{Mirror-sector parity.} The mirror $M$ perpendicular to $\mathbf a_1-\mathbf a_3$ maps $(k_1,k_2,k_3)\to(k_3,k_2,k_1)$; its invariant plane $k_1=k_3$ contains $\Gamma$, $Z$, one $F$ point $(\frac12,0,\frac12)$, and one $L$ point $(0,\frac12,0)$. In this plane $C_2=IM$ acts as an in-plane inversion that commutes with $M$, so each mirror sector is an inversion-symmetric two-dimensional insulator whose Chern-number parity is the product of its inversion eigenvalues at the four in-plane TRIMs. Each Kramers pair contributes one state to each sector, so $(-1)^{n_M}=\prod_{K\in\{\Gamma,Z,F,L\}}(-1)^{N^-_K}$, which gives $(-1)^{29}$ for the STI and $(-1)^{30}$ for $\GF$: $n_M$ is odd in the STI and even in the $\GF$ phase. No combination of inversion eigenvalues fixes $n_M$ modulo 4.

\paragraph*{Relation to the rocksalt structure.} The cation sites form an fcc lattice with primitive vectors $\mathbf f_i=\frac12(-\mathbf a_i+\mathbf a_j+\mathbf a_k)$, so that $\mathbf a_i=\mathbf f_j+\mathbf f_k$ and the reduced momenta obey $k_i=\kappa_j+\kappa_k$, where $\kappa$ are reduced coordinates in the fcc reciprocal basis. The four fcc $L$ points $\kappa=(\frac12,0,0)$, $(0,\frac12,0)$, $(0,0,\frac12)$, and $(\frac12,\frac12,\frac12)$ map onto $(0,\frac12,\frac12)$, $(\frac12,0,\frac12)$, $(\frac12,\frac12,0)$, and $(1,1,1)\equiv\Gamma$: the three $F$ points and $\Gamma$. The three mirrors of $R\bar 3m$ are the three $\{1\bar10\}$ mirrors of the rocksalt parent that contain the ordering axis, and each mirror plane of $R\bar3m$ contains the images ($\Gamma$ and one $F$) of the two $L$ points lying in the corresponding rocksalt mirror plane. Inversion at all four $L$ points of a rocksalt insulator gives the SnTe-class topological crystalline insulator with $|n_M|=2$ on these planes~\cite{Hsieh2012}.

\paragraph*{Gauge of the Wannier models.} The archived Wannier functions are maximally localized (1000 iterations after disentanglement) and do not form a mirror-symmetric set: their centers are not mapped onto one another by $M$, no $k$-independent unitary intertwines $H(\mathbf R)$ and $H(M\mathbf R)$, and band energies at $\mathbf k$ and $M\mathbf k$ differ by up to 27~meV in the measured-lattice model, compared with its bulk gap of 37~meV. A gauge-exact mirror-resolved Wilson loop~\cite{Rauch2021} requires symmetry-adapted Wannier functions; a symmetrized Hamiltonian $\frac12(H+MHM^{-1})$ is not defined without the representation of $M$ in the Wannier basis. The mirror Chern number of the $\GF$ phase is therefore established by the parity constraint and the rocksalt correspondence above, and the surface spectra of main-text Fig.~8 are consistent with it.

\section{Surface spectra}

\begin{figure}[htbp]
\includegraphics[width=\textwidth]{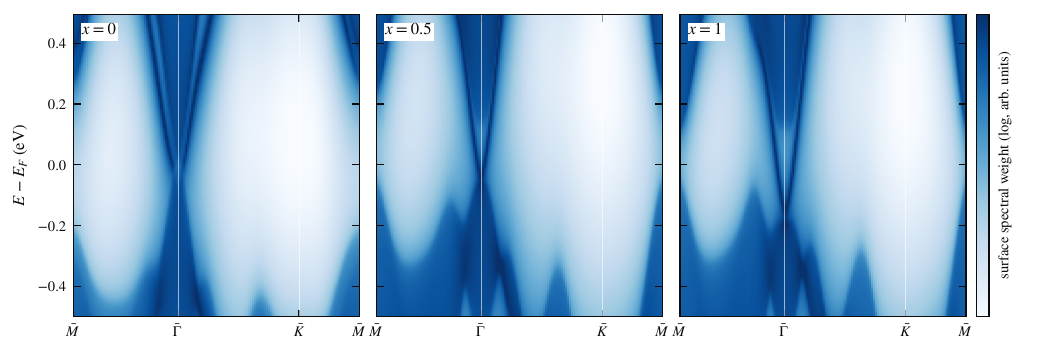}
\caption{Spectral function of the semi-infinite (0001) surface (logarithmic scale) for $x=0$, 0.5, and 1 at the equilibrium geometries, from the iterative Green's-function method~\cite{Sancho1985,Wu2018}.}
\label{fig:surface}
\end{figure}

The (0001) slabs of main-text Fig.~8 consist of 60 unit layers spanned by $\mathbf a_1-\mathbf a_2$ and $\mathbf a_2-\mathbf a_3$ and stacked along $\mathbf a_3$, built directly from the Wannier Hamiltonians without surface relaxation. The mirror-invariant line is the surface momentum line $k_x=0$ through $\bar\Gamma$ and the $\bar M$ point $(\frac12,-\frac12)$ of the reduced surface basis. A state is assigned to a surface when more than half of its weight lies in the outermost three unit layers of that surface. Figure~\ref{fig:surface} shows the semi-infinite (0001) spectral functions of the equilibrium STI models.

\section{Rigid scaling versus hydrostatic relaxation}

\begin{figure}[htbp]
\includegraphics[width=\textwidth]{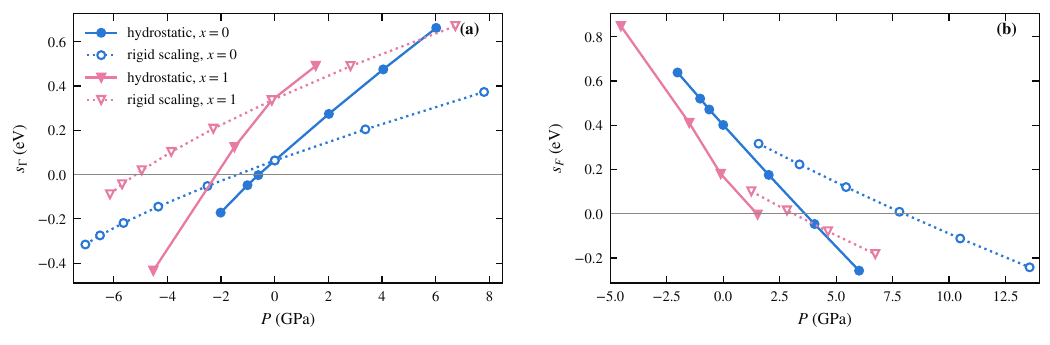}
\caption{(a) $s_\Gamma$ and (b) $s_F$ versus pressure for $x=0$ and 1 along the hydrostatic paths (filled symbols) and for rigid scaling at fixed $c/a$ and $u$ (open symbols).}
\label{fig:rigid}
\end{figure}

Figure~\ref{fig:rigid} and Table~\ref{tab:rigid} compare the hydrostatic results with isotropic scaling of the equilibrium cell at fixed $c/a$ and $u$. Rigid scaling misses the decrease of $c/a$ and the increase of $u$ under compression. It therefore underestimates $\partial s_\Gamma/\partial P$ and $|\partial s_F/\partial P|$ by a factor of 2--3, places $P_c$ 0.8--3.0~GPa too low and $P_F$ 1.6--4.4~GPa too high, and produces a spurious soft mode in \tls{} ($-0.56$~THz at $F$, Table~\ref{tab:phon}).

\begin{table}[htbp]
\caption{Transition pressures (GPa, PBE scale) from rigid scaling and from hydrostatic relaxation.}
\label{tab:rigid}
\begin{ruledtabular}
\begin{tabular}{ccccc}
$x$ & $P_c$ (rigid) & $P_c$ (hydrostatic) & $P_F$ (rigid) & $P_F$ (hydrostatic) \\
\hline
0.00 & $-1.39$ & $-0.59$ & $8.00$ & $3.62$ \\
0.20 & $-2.57$ & $-1.04$ & $7.23$ & $3.21$ \\
0.50 & $-3.90$ & $-1.68$ & $5.74$ & $2.54$ \\
0.80 & $-4.78$ & $-1.95$ & $4.11$ & $1.93$ \\
1.00 & $-5.18$ & $-2.18$ & $3.11$ & $1.49$ \\
\end{tabular}
\end{ruledtabular}

\end{table}

\section{Phonons}

Table~\ref{tab:phon} summarizes the lowest phonon frequency at $F$ ($2\times2\times2$ supercells, PBE without SOC). The equilibrium structures of $x=0$, 0.5, and 1 have no imaginary modes along $\Gamma$--$Z$--$F$--$\Gamma$--$L$. For the hydrostatically relaxed \tls{} structures under tension the lowest $F$ mode is $+0.654$~THz at $-0.614$~GPa and $-0.078$~THz at $-1.017$~GPa; interpolation of $\nu^2$ places the instability at $-1.01$~GPa.

\begin{table}[htbp]
\caption{Lowest phonon frequency at $F$ (negative values denote imaginary frequencies).}
\label{tab:phon}
\begin{ruledtabular}
\begin{tabular}{clcc}
$x$ & Geometry & $P$ (GPa) & $\nu_{\min}(F)$ (THz) \\
\hline
0.00 & equilibrium & $0.000$ & $0.925$ \\
0.50 & equilibrium & $-0.039$ & $0.965$ \\
1.00 & equilibrium & $-0.107$ & $0.928$ \\
0.00 & hydrostatic & $-0.614$ & $0.654$ \\
0.00 & hydrostatic & $-1.017$ & $-0.078$ \\
0.00 & rigid scaling, $s=1.011$ & --- & $-0.557$ \\
\end{tabular}
\end{ruledtabular}

\end{table}

\section{Data and code}

The deposit~\cite{ZenodoPaperA} contains the inputs and outputs of all calculations used here, the extracted data in CSV format, and five scripts: \texttt{paperA\_analysis.py} (parity, indicators, boundaries including leave-one-out, fits, run audits), \texttt{paperA\_calibration.py} (force corrections, measured-lattice gaps, calibration, band edges), \texttt{paperA\_surface.py} (slab spectra), \texttt{paperA\_tables.py}, and \texttt{paperA\_figures.py}. Together they regenerate every number, table, and figure of the main text and of this Supplemental Material.

\bibliography{paperA}